\documentclass[11pt]{article}

\usepackage[T1]{fontenc}
\usepackage{lmodern}
\usepackage[a4paper,margin=2.5cm]{geometry}
\usepackage{amsmath,amssymb}
\usepackage{graphicx}
\usepackage[version=4]{mhchem}
\usepackage{xcolor}
\usepackage{authblk}
\usepackage[font=small,labelfont=bf]{caption}
\usepackage[colorlinks=true,linkcolor=blue,citecolor=blue,urlcolor=blue]{hyperref}

\title{Tailoring group birefringence in yttrium iron garnet ridge waveguides for integrated optomagnonics}

\author[1]{Lars Peeters}
\author[1]{Luk\'{a}\v{s} Flaj\v{s}man}
\author[1,*]{Sebastiaan van Dijken}
\affil[1]{NanoSpin, Department of Applied Physics, Aalto University School of Science, P.O. Box 15100, FI-00076 Aalto, Finland}
\affil[*]{sebastiaan.van.dijken@aalto.fi}
\date{}

\begin{document}

\maketitle
\begin{abstract}
Yttrium iron garnet (YIG) on gadolinium gallium garnet (GGG) is a leading material platform for integrated optomagnonics. Here, we fabricate wet-etched YIG ridge waveguides on GGG with heights of 0.26--1.25~$\mu$m and characterize their transmission, guided-mode content, mode profiles, and modal dispersion at telecom wavelengths. The strongly asymmetric cross-sections produce a geometric phase birefringence of $1.2$--$4.9\times10^{-2}$. Polarization beating spectroscopy yields group birefringence magnitudes of $1.5$--$2.2\times10^{-2}$, in agreement with finite-element simulations. Together with these simulations, the opposite chirp of the beating fringes shows that the waveguide array straddles a zero-group-birefringence condition near a height of 610~nm. These results establish design rules for polarization-maintaining routing and spectrally uniform, multimode triple-resonant optomagnonic cavities.
\end{abstract}

\section{Introduction}
Hybrid quantum systems combine physical degrees of freedom that operate at vastly different frequencies, such as superconducting circuits at microwave frequencies and photons at optical frequencies, on a common platform~\cite{Kurizki2015}. Interconnecting such systems over long distances requires coherent microwave-to-optical transducers~\cite{Lauk2020, Lambert2020, Han2021, Sekine2026}, which are being pursued with electro-optic~\cite{Holzgrafe2020} and optomechanical~\cite{Mirhosseini2020} devices. Magnons, the quanta of collective spin excitations in magnetically ordered materials, offer a complementary route. They couple strongly to microwave photons through the magnetic-dipole interaction~\cite{Huebl2013, Tabuchi2015}, to phonons through magnetostriction~\cite{Zhang2016}, and to optical photons through the magneto-optical (Faraday and Cotton--Mouton) interaction~\cite{Osada2016, Hisatomi2016}. Magnons can therefore act as a common, frequency-tunable intermediary between otherwise disconnected domains~\cite{Lachance-Quirion2019, Rameshti2022, Yuan2022}.

Yttrium iron garnet (YIG, \ce{Y3Fe5O12}) is the material of choice for hybrid magnonics. It combines an exceptionally low Gilbert damping~\cite{Serga2010, Chumak2015, Hauser2016, Dubs2017, Qin2018} with low optical absorption in the near-infrared~\cite{Wood1967, Wemple1974}. Optomagnonic Brillouin light scattering has been demonstrated in millimeter-scale YIG spheres supporting optical whispering-gallery modes~\cite{Osada2016, Haigh2015, Zhang2016_WGM, Haigh2016}. In these systems, however, the single-magnon optomagnonic coupling rate is weak because the optical and magnonic modes occupy very different volumes. Theory shows that the coupling increases strongly when both excitations are confined to wavelength-scale volumes~\cite{Kusminskiy2016}. This has motivated thin-film and microstructured YIG cavities~\cite{Haigh2020, Rashedi2025}, as well as YIG ridge waveguides operated as Fabry--P\'erot (FP) cavities, in which microwave-to-optical conversion~\cite{Zhu2020} and the inverse Faraday effect~\cite{Zhu2022} have been demonstrated. In such integrated architectures, optical waveguides are the backbone that routes, confines, and interfaces light with the magnonic elements.

Monolithic YIG waveguides on garnet substrates are attractive for this purpose for three reasons. First, single-crystalline YIG films with the lowest damping are grown by liquid-phase epitaxy (LPE) on lattice-matched gadolinium gallium garnet (GGG)~\cite{Dubs2017}. Second, YIG and its garnet substrates have nearly identical thermal expansion~\cite{Geller1969}, which ensures structural integrity during cryogenic cycling. The identification of garnet substrates that preserve low damping at millikelvin temperatures is an active field of research~\cite{Serha2025, Serha2026, Guguschev2026, Abrao2025}. Third, the light is guided inside the magnetic material itself, which maximizes the overlap between the optical and magnonic modes. Heterogeneously integrated platforms, in which a magneto-optical garnet cladding interacts only with the evanescent field~\cite{Shoji2008, Bi2011, Stadler2014, Zhang2019}, cannot offer this overlap. Beyond optomagnonics, garnet waveguides have a long history in integrated magneto-optics, including mode converters, Faraday rotators, and isolators~\cite{Tien1972, Hepner1975, Castera1977, Wolfe1985, Wolfe1987, Wolfe1990, Dotsch2005}. More recent applications include nonreciprocal photonic circuits~\cite{Bi2011, Stadler2014, Zhang2019}, nonvolatile magneto-optical memory for photonic in-memory computing~\cite{Pintus2025}, and the optical readout of spin waves for magnonic signal processing~\cite{Chumak2015, Zhu2022}. In all of these applications, device performance is governed not only by the magneto-optical material but also by the cross-sectional geometry of the waveguide.

The cross-section sets both the optical confinement and the polarization properties of the guided modes. Geometric confinement lifts the degeneracy between the quasi-transverse-electric (TE) and quasi-transverse-magnetic (TM) eigenmodes and introduces a phase birefringence $\Delta n = n_{\mathrm{TE}}-n_{\mathrm{TM}}$, where $n_{\mathrm{TE}}$ and $n_{\mathrm{TM}}$ are the effective indices. The associated propagation-constant mismatch at wavelength $\lambda$, $\Delta\beta = 2\pi\Delta n/\lambda$, limits magneto-optically driven TE--TM conversion and thereby reduces the effective Faraday rotation per unit length~\cite{Wolfe1987, Liu2014}. Minimizing $\Delta n$ has therefore been a central design goal for nonreciprocal garnet waveguides~\cite{Dotsch2005, Wolfe1987}. Early studies established that $\Delta\beta$ depends strongly on the channel geometry~\cite{Pross1990} and tuned it by external stress~\cite{Dammann1986}, by growing the garnet films under compressive strain~\cite{Wolfe1987}, and by controlling the etch depth of ridge waveguides~\cite{Wolfe1990}. Conversely, a large $\Delta n$ suppresses polarization crosstalk in passive routing sections. In optomagnonic waveguides, $\Delta\beta$ must be supplied by the magnon wavevector, so that $\Delta n$ also selects which magnon wavelengths can mediate TE--TM scattering~\cite{Stancil1991}.

The cross-section also controls the group birefringence
\begin{equation}
\Delta n_g = n_{g,\mathrm{TE}}-n_{g,\mathrm{TM}} = \Delta n - \lambda\frac{\partial \Delta n}{\partial\lambda},
\label{eq:dng}
\end{equation}
which depends on both the magnitude and the dispersion of $\Delta n$~\cite{Snyder1983, Okamoto2006}. Because the two terms in Eq.~\ref{eq:dng} can compensate, $\Delta n_g$ can pass through zero for specific geometries. At such a zero-group-birefringence (ZGB) condition, TE and TM modes travel at equal group velocities despite their different phase velocities, which eliminates the temporal walk-off between orthogonally polarized wave packets. The ZGB condition has been exploited in silicon photonics for broadband polarization-insensitive operation, group-delay-matched polarization interferometry, and the generation of polarization-entangled photons~\cite{Duchesne2007, Zhukovsky2012, Bryant2025}.

The ZGB condition has a direct consequence for optomagnonic FP cavities, where magnons scatter photons between TE and TM resonances~\cite{Zhu2020, Haigh2016}. In such a cavity, $\Delta n$ determines the frequency splitting between neighboring TE and TM resonances, whereas $\Delta n_g$ determines the difference between their free spectral ranges (FSRs). For $\Delta n_g\neq 0$ the two resonance combs walk off from each other, so the TE--TM splitting changes from one longitudinal mode to the next. A magnon of fixed frequency can then fulfill the triple-resonance condition for only a single mode pair. At the ZGB condition the two combs are parallel, and the triple-resonance condition is met simultaneously for many longitudinal mode pairs. This enables comb-enhanced and frequency-multiplexed microwave-to-optical conversion~\cite{Yang2025}, in analogy to multimode cavity schemes in atomic and optical frequency-comb physics~\cite{Thorpe2008, Djujic2026}.

In this work, we fabricate multimode YIG ridge waveguides on GGG with systematically varied cross-sections by wet etching in hot phosphoric acid and characterize their optical properties at telecom wavelengths. We combine insertion-loss measurements, spatially resolved mode imaging with deconvolution of the probe response, polarization beating spectroscopy, and finite-element eigenmode simulations based on the measured cross-sections. This work makes three advances. (i) We provide, to our knowledge, the first geometry-resolved optical characterization of YIG ridge waveguides on GGG, including guided-mode content, mode profiles, polarization hybridization, and loss. (ii) We measure the group birefringence of YIG waveguides and its spectral dispersion, and show that the chirp of the polarization-beating fringes is a sign-sensitive probe that locates the waveguides relative to the ZGB condition. (iii) We translate these results into design rules for YIG waveguides, quantify the benefit of the ZGB condition for multimode triple-resonant optomagnonic cavities, and identify the fabrication tolerances and loss targets required to exploit it.

\section{Methods}
\subsection{Waveguide fabrication}
The fabrication follows the main steps reported by Zhu \textit{et al.}~\cite{Zhu2022}. We used commercially available, 4.91-$\mu$m-thick single-crystalline YIG films grown by LPE on (111)-oriented GGG substrates ($10\times10$~mm$^2$). After ultrasonic cleaning in acetone and isopropyl alcohol, a 250-nm-thick \ce{SiO2} hard mask was deposited by radio-frequency (RF) magnetron sputtering. Stripes of a negative-tone electron-beam resist, 8~mm long with nominal widths of 5, 4, 3, 2, and 1~$\mu$m for waveguides WG1 to WG5, were defined by electron-beam lithography (EBL) and transferred into the \ce{SiO2} mask by reactive ion etching (RIE) with fluorine chemistry. The YIG ridges were then formed by wet etching in 85\% phosphoric acid at 160~$^\circ$C for 14~min, and the remaining \ce{SiO2} was removed in hydrofluoric acid. The YIG film was etched through to the substrate, so that the ridges stand directly on GGG without a residual slab. The waveguides were fabricated parallel to the $[\bar{1}\bar{1}2]$ crystallographic direction to obtain symmetric ridge cross-sections \cite{Pross1988}. Optical end facets were prepared by mechanical dicing followed by sequential mechanical polishing with progressively finer abrasives. The final step used a cloth plate and an alkaline (pH~$=10$) colloidal silica suspension with a particle diameter of approximately 40~nm, followed by cleaning in piranha solution. All process details are given in Supplement 1, Section S1. The waveguide cross-sections, surface morphology, and facet quality were characterized by scanning electron microscopy (SEM) and atomic force microscopy (AFM; Bruker Dimension Icon).

\subsection{Numerical modeling}
Eigenmodes were computed with the finite-element method (FEM) in COMSOL Multiphysics, using cross-sections parameterized from the AFM height profiles (Supplement 1, Section S2) and the wavelength-dependent refractive indices of YIG~\cite{Huang1982} and GGG~\cite{Wood1990}. Both materials are cubic and were treated as optically isotropic. Growth- and stress-induced birefringence in LPE garnet films is of order $10^{-4}$
~\cite{Pross1990, Dammann1986}, about two orders of magnitude below the geometric birefringence of the present waveguides ($1.2$--$4.9\times10^{-2}$, Section~\ref{sec:modes}). The geometric parameters of the cross-section are defined in Fig.~\ref{fig:SEM}(e). The coordinate system is defined with $x$ along the substrate plane (lateral), $z$ along the surface normal (vertical), and $y$ along the propagation direction. A mode is considered guided when $n_{\mathrm{GGG}}<n_{\mathrm{eff}}<n_{\mathrm{YIG}}$. Modes are classified by their horizontal and vertical polarization fractions,
\begin{equation}
f_{\mathrm{TE}}=\frac{\iint_\Omega |E_x|^2\,dA}{\iint_\Omega \left(|E_x|^2 +|E_z|^2\right)dA},\qquad f_{\mathrm{TM}}=1-f_{\mathrm{TE}},
\label{eq:fTE}
\end{equation}
where $E_x$ and $E_z$ are the horizontal and vertical components of the modal electric field and $\Omega$ is the full simulation domain. Modes with $f_{\mathrm{TE}}>0.6$ ($f_{\mathrm{TM}}>0.6$) are labeled TE-like (TM-like), and the remaining modes are labeled as mixed polarization~\cite{Kaushalram2020}. Group indices and the group birefringence are obtained from the wavelength dependence of $n_{\mathrm{eff}}$ according to $n_g = n_{\mathrm{eff}}-\lambda\,\partial n_{\mathrm{eff}}/\partial\lambda$ and Eq.~\ref{eq:dng}.

\begin{figure}[htbp]
\centering
\includegraphics[width=0.95\linewidth]{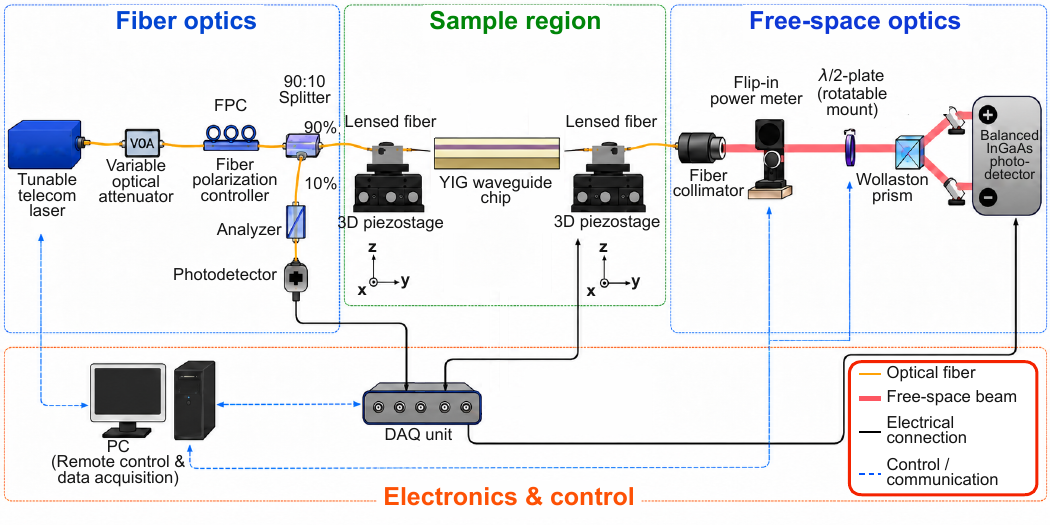}
\caption{Fiber-coupled setup for optical and polarimetric characterization of the YIG waveguides. Light from a continuously tunable laser passes through a variable optical attenuator (VOA) and a three-paddle fiber polarization controller (FPC) and is coupled into the waveguide by a lensed fiber mounted on a three-axis piezo stage. A second lensed fiber collects the transmitted light, which is collimated into free space and analyzed by a rotatable half-wave plate (HWP), a Wollaston prism, and a balanced InGaAs photodetector. A flip-in power meter measures the absolute transmitted power. Scanning the collecting fiber across the output facet yields spatially resolved mode maps. A data acquisition (DAQ) unit records the detector signals and controls the piezo stages.}
\label{fig:setup}
\end{figure}

\subsection{Optical characterization}
The optical measurements were performed with the fiber-coupled setup shown in Fig.~\ref{fig:setup}. A continuously tunable external-cavity diode laser (ECDL; Toptica) covering 1510--1630~nm was coupled into the waveguides with single-mode lensed fibers (OZ Optics) mounted on three-axis piezo stages. A variable optical attenuator (VOA) and a fiber polarization controller (FPC) set the optical power and input polarization. The light collected by the output lensed fiber was collimated into free space and passed through a half-wave plate (HWP) in a motorized rotation mount and a calcite Wollaston prism, which directed the two orthogonal polarization components to the two photodiodes of a balanced InGaAs detector. Rotating the HWP selects the polarization basis of the analysis. A flip-in power meter measured the absolute transmitted power $P_{\mathrm{out}}$, from which the insertion loss
\begin{equation}
\mathrm{IL}=-10 \log_{10}\left(\frac{P_{\mathrm{out}}}{P_{\mathrm{in}}}\right)
\label{eq:IL}
\end{equation}
was obtained, with $P_{\mathrm{in}}$ the power in the input fiber. The waveguide length was measured both with a ruler ($L=6.6$~mm) and from the FP fringes formed by the reflections at the two end facets~\cite{Regener1985}. For WG2, the fringe spacing $\Delta\lambda_{\mathrm{FP}}=77.5\pm0.2$~pm at $\lambda=1525.6$~nm, together with the simulated group index $n_g=2.288$ of the fundamental TE mode (TE$_0$), yields $L=\lambda^2/(2n_g\Delta\lambda_{\mathrm{FP}})=6.56$~mm (Supplement 1, Section S3). The two values agree within 1\%, and we use $L=6.56$~mm throughout. 

The group birefringence was measured by polarization beating spectroscopy~\cite{Rashleigh1983, Grudinin1986, Duchesne2007}. Linearly polarized light was launched at $45^\circ$ to the waveguide eigenaxes, so that the TE$_0$ and TM$_0$ modes were excited with nearly equal amplitudes. The relative phase accumulated by the two modes over the waveguide length,
\begin{equation}
\phi(\lambda)=\frac{2\pi\,\Delta n(\lambda)\,L}{\lambda},
\label{eq:phase}
\end{equation}
causes the output polarization to evolve periodically with wavelength. With the HWP set such that the analysis basis is rotated by $45^\circ$ with respect to the eigenaxes, the normalized balanced signal is
\begin{equation}
V_{\mathrm{norm}}\equiv\frac{V_1-V_2}{V_1+V_2}=\frac{2\sqrt{P_{\mathrm{TE}}P_{\mathrm{TM}}}}{P_{\mathrm{TE}}+P_{\mathrm{TM}}}\cos\left[\phi(\lambda)+\phi_0\right],
\label{eq:Vnorm}
\end{equation}
where $V_{1,2}$ are the photodiode signals, $P_{\mathrm{TE}}$ and $P_{\mathrm{TM}}$ are the powers carried by the two modes, and $\phi_0$ is a constant phase. Equation~\ref{eq:Vnorm} assumes that the TE and TM components are mutually coherent at the output. This holds because their optical group-path difference, $|\Delta n_g|L\approx0.13$~mm (a group delay of about 0.4~ps), is many orders of magnitude smaller than the coherence length of the ECDL ($L_{\mathrm{coh}}\gtrsim1$~km). Because $d\phi/d\lambda = -2\pi L\,\Delta n_g/\lambda^2$, the fringe period is
\begin{equation}
\Delta\lambda_P=\frac{\lambda^2}{|\Delta n_g|\,L}.
\label{eq:period}
\end{equation}
The polarization beating thus measures $|\Delta n_g|$ rather than $\Delta n$, and it is insensitive to the unknown integer number of beat lengths contained in $L$.

Spatially resolved intensity maps of the guided modes were recorded by raster-scanning the collecting lensed fiber across the output facet in the $(x,z)$ plane. The measured map $I(x,z)$ is modeled as the convolution of the mode intensity $M(x,z)$ with the probe response $G(x,z)$ of the lensed fiber, $I = M\ast G$. We determined $G$ independently from knife-edge and fiber-to-fiber measurements, which yield a $1/e^2$ spot diameter of $2w_0=2.54\pm0.15$~$\mu$m (Supplement 1, Section S4)\cite{Khosrofian1983, Rodrigues2023}. The maps were analyzed in two complementary ways. In a forward model, the simulated mode intensity is convolved with $G$, allowing for a small defocus, and fitted to the measured map by minimizing the mean squared error (MSE). In an inverse approach, the measured maps are deconvolved with the Richardson--Lucy (RL) algorithm~\cite{Richardson1972, Lucy1974}.

\begin{figure}[htbp]
\centering
\includegraphics[width=0.95\linewidth]{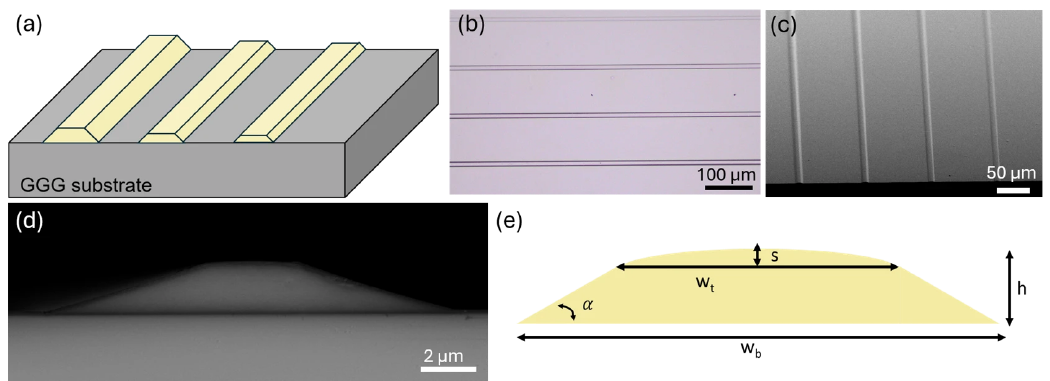}
\caption{YIG ridge waveguides on GGG. (a) Schematic of the waveguide array. (b) Optical top-view micrograph of the waveguides. (c) Oblique-view SEM image of the array. (d) Cross-sectional SEM image of the polished end facet of WG1, showing the trapezoidal cross-section with shallow sidewalls and a rounded top that result from isotropic wet etching. A 10-nm-thick Al layer was deposited for SEM imaging. (e) Parameterization of the waveguide cross-section used in the simulations: base width $w_b$, sidewall angle $\alpha$, top width $w_t$, height $h$, and sagitta $s$ of the rounded top.}
\label{fig:SEM}
\end{figure}

\begin{figure}[htbp]
\centering
\includegraphics[width=0.95\linewidth]{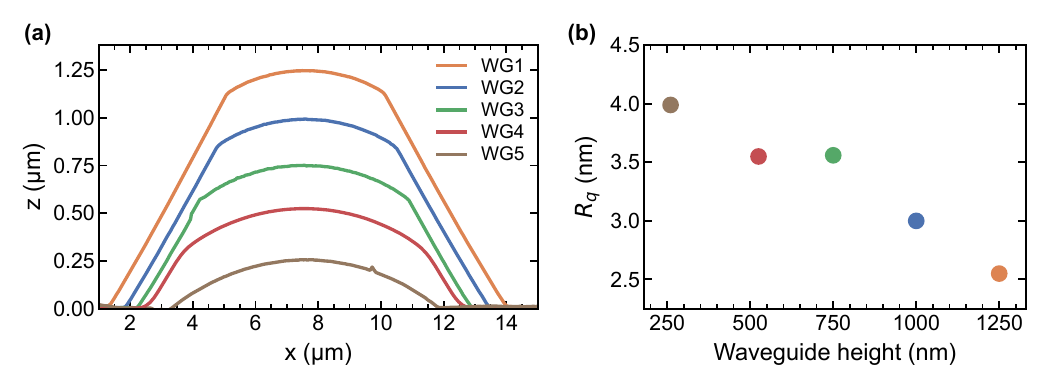}
\caption{Cross-sectional geometry and surface roughness of the waveguides. (a) AFM height profiles of WG1--WG5 (note the different horizontal and vertical scales). Narrower mask stripes produce lower ridges because the hard mask detaches earlier during wet etching. (b) Root-mean-square roughness $R_q$ of the waveguide top surfaces versus waveguide height. The fitted cross-sectional parameters are listed in Table~S1 of Supplement 1.}
\label{fig:AFM}
\end{figure}

\section{Results}
\subsection{Waveguide geometry and surface morphology}
Figures~\ref{fig:SEM} and \ref{fig:AFM}(a) show the fabricated waveguides. All ridges have trapezoidal cross-sections with sidewalls inclined by $\alpha=15$--$16^\circ$
with respect to the substrate plane and a rounded top surface. Their heights decrease from $h=1.25$~$\mu$m (WG1) to $0.26$~$\mu$m (WG5), while their base widths $w_b$ decrease from 12.8 to 8.6~$\mu$m (Supplement 1, Table~S1). The cross-sections are therefore strongly flattened, with widths exceeding heights by roughly an order of magnitude. These features result from the predominantly isotropic wet etching of YIG in phosphoric acid, with crystal-plane-dependent etch rates adding an anisotropic contribution to the sidewall profile. Because the half-widths of the mask stripes (0.5--2.5~$\mu$m) are smaller than the film thickness, lateral etching completely undercuts the \ce{SiO2} mask, which then detaches during the etch. After detachment, the exposed ridge top is etched further. This produces the rounded profile and makes the final height a monotonic function of the mask width, because narrower masks detach earlier. A single etching step thus yields an array of waveguides with systematically varied heights, which we exploit below as a geometry series.

The base widths exceed the mask widths considerably, which indicates a reduced etch rate near the mask edges. Wet etching of garnets in hot phosphoric acid converts the cations into phosphates and releases water, as reported for yttrium aluminum garnet~\cite{Rodenas2019}. By analogy, and consistent with chemical polishing studies of YIG~\cite{Hisatake1969}, the dissolution of YIG is expected to proceed as \ce{Y3Fe5O12 + 8H3PO4 -> 3YPO4 + 5FePO4 + 12H2O}. Each formula unit of YIG thus consumes eight acid molecules and releases twelve water molecules. Near the mask edges, where YIG is attacked both vertically and laterally, this can locally deplete \ce{H3PO4} and enrich the etchant in reaction products. The resulting lower acid concentration would reduce the local etch rate. The root-mean-square (RMS) roughness
$R_q$ of the top surfaces was extracted from the autocorrelation function (ACF) of the two-dimensional AFM height map. The ACF was computed as a function of the displacement along the propagation direction, averaged over all scan lines across the waveguide top, and fitted with an exponential decay. The RMS roughness ranges from 2.5 to 4~nm and increases for lower waveguides [Fig.~\ref{fig:AFM}(b)]. This trend is consistent with the longer exposure of the ridge tops to the etchant after the earlier mask detachment.

\begin{table}[htbp]
\centering
\caption{Measured output power $P_{\mathrm{out}}$ and insertion loss IL [Eq.~\ref{eq:IL}] for TE and TM input polarization at $\lambda=1550$~nm and $P_{\mathrm{in}}=16.02$~mW. The values include both fiber-to-chip coupling losses. PDL is the polarization-dependent loss.}
\label{tab:IL}
\begin{tabular}{cccccccc}
\hline
WG & $h$ ($\mu$m) & $P_{\mathrm{out,TE}}$ ($\mu$W) & $P_{\mathrm{out,TM}}$ ($\mu$W) & IL$_{\mathrm{TE}}$ (dB) & IL$_{\mathrm{TM}}$ (dB) & PDL (dB)\\
\hline
1 & 1.25 & 70  & 30  & 23.6 & 27.3 & 3.7\\
2 & 1.00 & 225 & 220 & 18.5 & 18.6 & 0.1\\
3 & 0.75 & 485 & 470 & 15.2 & 15.3 & $<0.2$\\
4 & 0.53 & 520 & 525 & 14.9 & 14.9 & $<0.1$\\
5 & 0.26 & 3.7 & n.d. & 36.4 & $>50$ & --\\
\hline
\multicolumn{7}{l}{\footnotesize n.d.: not detected (below the detection limit of the power meter).}\\
\end{tabular}
\end{table}

\subsection{Transmission and loss}
Table~\ref{tab:IL} summarizes the insertion losses. WG2--WG4 show low polarization-dependent loss (PDL $\leq0.2$~dB), and their insertion loss decreases from 18.6 to 14.9~dB with decreasing cross-section. Because all waveguides share the same length and facet preparation, we attribute this trend mainly to the coupling efficiency. As the cross-section decreases, fewer guided modes are supported (Section~\ref{sec:modes}), so a larger fraction of the launched power couples into, and remains in, the low-order modes collected by the output fiber. A substantial contribution to the insertion loss is expected from the facets. The refractive-index contrast between YIG ($n=2.20$) and air gives a Fresnel reflectance of about 0.14 (0.66~dB) per facet. In addition, the field of the lensed fiber ($2w_0=2.54$~$\mu$m) is poorly matched to the strongly flattened waveguide modes, whose vertical extent is only about 0.65~$\mu$m (Section~\ref{sec:profiles}). WG1 deviates from the trend, with IL$_{\mathrm{TE}}=23.6$~dB and PDL $=3.7$~dB. We attribute this to the excitation of many higher-order modes and to polarization hybridization in this waveguide (Section~\ref{sec:modes}). WG5 transmits only weakly for TE input, and no TM transmission is detected, in line with the absence of guided modes predicted for this height.

From the contrast of the FP fringes of WG2 (Supplement 1, Section S3), we obtain an upper bound of 13.8~dB/cm for the propagation loss~\cite{Regener1985, Feuchter1994}. Combining the insertion loss with a coupling loss of 3--6~dB per facet, which is typical for lensed-fiber coupling to high-index waveguides~\cite{Boes2018, Zhu2023}, gives a consistent range of approximately 10--14~dB/cm for WG2 and 4--14~dB/cm for WG4. These values are far above the intrinsic absorption of YIG at 1550~nm (about 0.13~dB/cm~\cite{Zhu2020, Wood1967}). The propagation loss is therefore dominated by extrinsic contributions, such as scattering at the etched surfaces~\cite{Payne1994} and intermodal coupling in these multimode waveguides. We discuss the implications in Section~\ref{sec:discussion}.

\begin{figure}[htbp]
\centering
\includegraphics[width=0.95\linewidth]{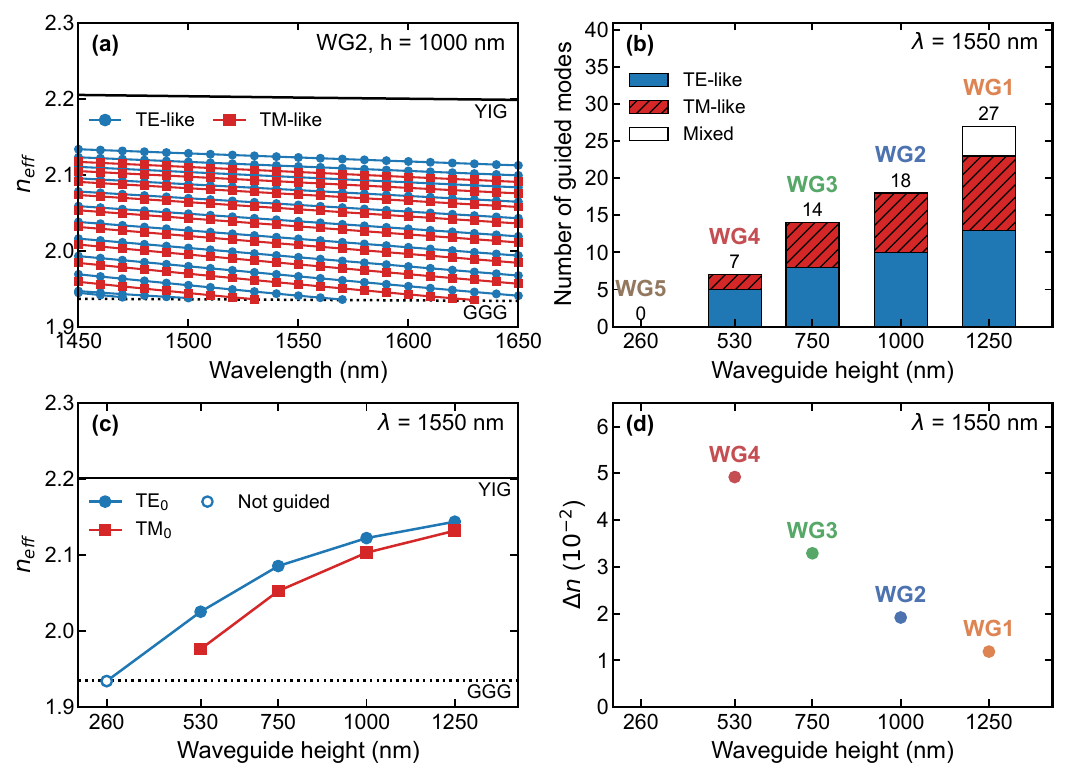}
\caption{Simulated guided modes of the YIG waveguides. (a) Effective index $n_{\mathrm{eff}}$ versus wavelength for all guided modes of WG2 ($h=1.00$~$\mu$m), classified as TE-like (circles) or TM-like (squares) by their polarization fraction [Eq.~\ref{eq:fTE}]. Higher-order modes reach cutoff at $n_{\mathrm{eff}}=n_{\mathrm{GGG}}$ (dotted line) with increasing wavelength. (b) Number of guided TE-like, TM-like, and mixed-polarization modes at $\lambda=1550$~nm versus waveguide height. The total number of guided modes is indicated above each bar. (c) Effective indices of the fundamental TE$_0$ and TM$_0$ modes at $\lambda=1550$~nm. The solid (dashed) line marks the refractive index of YIG (GGG). The TE$_0$ mode of WG5 (open circle) lies below $n_{\mathrm{GGG}}$ and is therefore not guided. (d) Phase birefringence $\Delta n=n_{\mathrm{eff,TE_0}}-n_{\mathrm{eff,TM_0}}$ at $\lambda=1550$~nm. The waveguide geometries are those of Fig.~\ref{fig:AFM} and Table~S1.}
\label{fig:modes}
\end{figure}

\subsection{Guided modes and phase birefringence}\label{sec:modes}
Figure~\ref{fig:modes}(a) shows the simulated effective indices of all guided modes of WG2. The modes form TE-like and TM-like families whose higher orders differ in the number of lateral lobes, because the lateral dimension exceeds the height by an order of magnitude. All effective indices decrease with increasing wavelength as the fields extend further into the substrate and the cladding. The highest-order modes successively reach cutoff at $n_{\mathrm{eff}}=n_{\mathrm{GGG}}$, which reduces the number of guided modes from 20 to 16 across the simulated wavelength range. 
The number of guided modes at $\lambda=1550$~nm decreases steeply with decreasing height, from 27 for WG1 to 7 for WG4 [Fig.~\ref{fig:modes}(b)]. Height is therefore the dominant geometric parameter, because it sets the confinement along the direction in which the mode is most compressed.

All modes of WG2--WG4 have a well-defined polarization. In WG1, by contrast, several modes have mixed polarization ($0.4<f_{\mathrm{TE}}<0.6$). For this cross-section the effective indices of the TM$_n$ and TE$_{n+1}$ modes are nearly degenerate. Because the air/YIG/GGG cross-section is vertically asymmetric, these modes couple and form anticrossings in which the polarization character is exchanged~\cite{Dai2012}. A width sweep (Supplement 1, Section S5) shows that the fabricated WG1 lies between the TM$_0$/TE$_1$ and TM$_1$/TE$_2$ anticrossings and that the higher-order pairs remain hybridized over a broad width range. Polarization hybridization in WG1 is consistent with its elevated insertion loss and PDL and with its irregular polarization-beating signal (Section~\ref{sec:beating}).

The effective indices of the fundamental TE$_0$ and TM$_0$ modes decrease with decreasing height [Fig.~\ref{fig:modes}(c)], with TM$_0$ approaching cutoff faster because its dominant field component is normal to the narrow dimension. For WG5 no TM mode is guided, and the TE$_0$ solution lies just below $n_{\mathrm{GGG}}$ and leaks into the substrate. This agrees with the measured high TE loss and absent TM transmission. The phase birefringence increases from $\Delta n=1.2\times10^{-2}$ for WG1 to $4.9\times10^{-2}$ for WG4 [Fig.~\ref{fig:modes}(d)]. Growth- and stress-induced contributions are two orders of magnitude smaller (Section~2.2), so this birefringence is predominantly geometric in origin. It corresponds to polarization beat lengths $L_B=\lambda/\Delta n$ of 32--130~$\mu$m, one to two orders of magnitude shorter than in polarization-maintaining optical fibers.

\begin{figure}[htbp]
\centering
\includegraphics[width=0.95\linewidth]{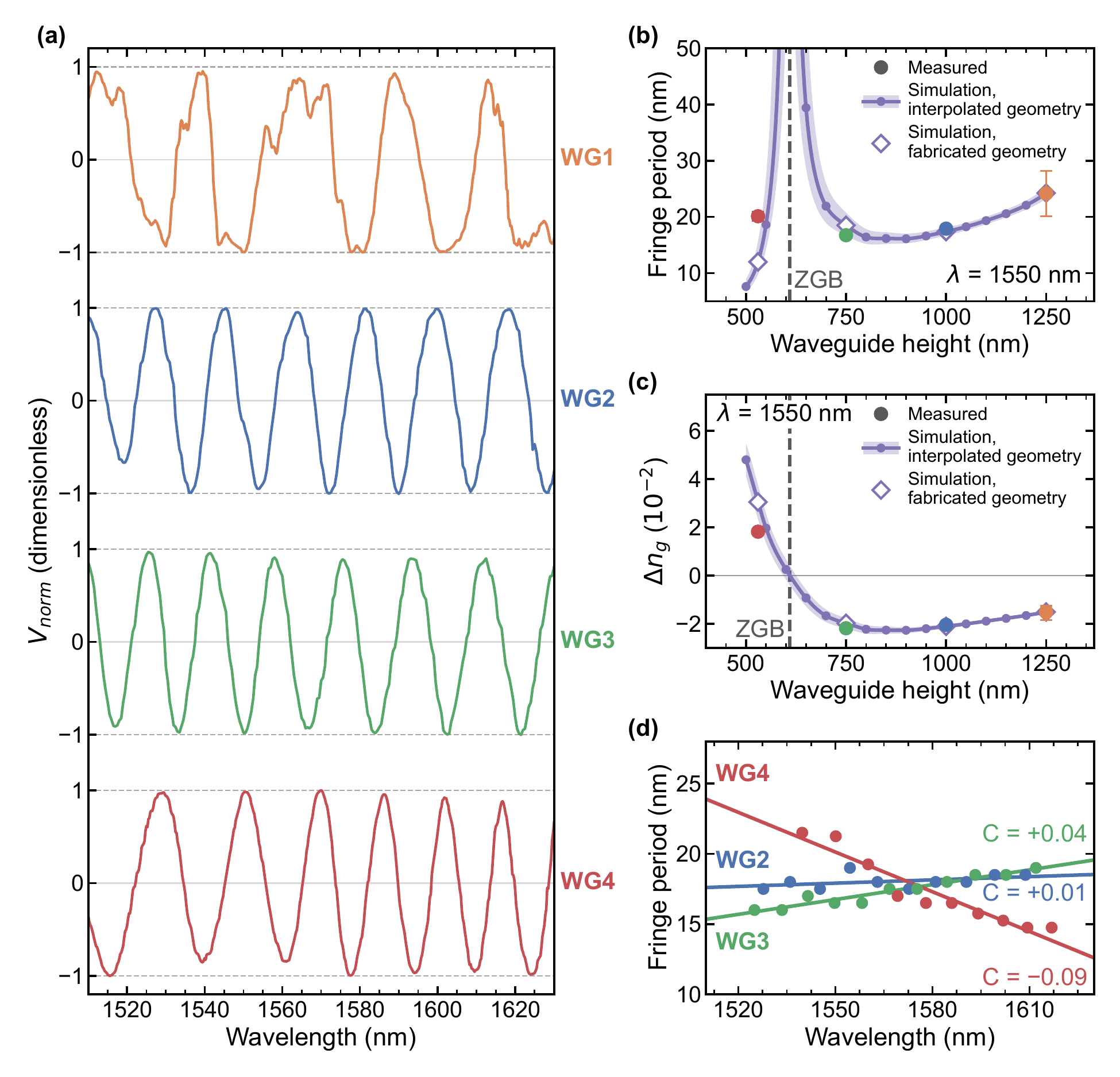}
\caption{Polarization beating and group birefringence. (a) Normalized balanced signal $V_{\mathrm{norm}}$ [Eq.~\ref{eq:Vnorm}] versus wavelength for WG1--WG4, with linear input polarization at $45^\circ$ to the waveguide eigenaxes. Traces are offset vertically. Solid lines mark $V_{\mathrm{norm}}=0$ and dashed lines mark $V_{\mathrm{norm}}=\pm1$. (b) Fringe period $\Delta\lambda_P$ at $\lambda=1550$~nm versus waveguide height. Circles are measured values. Open diamonds are simulations for the measured geometries (Table~S1), and the solid line and shaded band are simulations for geometries interpolated between them. The divergence of $\Delta\lambda_P$ marks the ZGB condition. (c) Group birefringence $\Delta n_g$ at $\lambda=1550$~nm obtained from (b) with Eq.~\ref{eq:period}. Measurement yields $|\Delta n_g|$, and the sign of the measured values is assigned from the simulation and the fringe chirp in (d). Experimental error bars reflect the variation of the local fringe period across the scan. The simulated band accounts for a $\pm10$~nm uncertainty in height and a $\pm0.01$ uncertainty in the refractive index of YIG. (d) Local fringe period versus wavelength for WG2--WG4 with linear fits. The slopes give the chirp rates $C$ listed in Table~\ref{tab:chirp}.}
\label{fig:beating}
\end{figure}

\subsection{Group birefringence from polarization beating}\label{sec:beating}
Figure~\ref{fig:beating}(a) shows the polarization beating signals of WG1--WG4. WG2--WG4 exhibit regular fringes with nearly full contrast ($|V_{\mathrm{norm}}|\approx1$). According to Eq.~\ref{eq:Vnorm}, full contrast requires that the TE$_0$ and TM$_0$ modes carry nearly equal power. These waveguides therefore show no significant polarization conversion by sidewall roughness, localized defects, or longitudinal perturbations along the 6.56-mm propagation length. In contrast, WG1 shows irregular fringes, consistent with the polarization hybridization discussed above and with the excitation of higher-order modes by the lensed fiber.

The fringe periods at 1550~nm range from 17 to 24~nm [Fig.~\ref{fig:beating}(b)], corresponding to $|\Delta n_g|=1.5$--$2.2\times10^{-2}$ [Fig.~\ref{fig:beating}(c)]. For WG1--WG3 the measured values agree with the simulations within the experimental uncertainty. The near-constant magnitude across the array hides a qualitative change in the simulated $\Delta n_g$. For tall waveguides, the dispersive term in Eq.~\ref{eq:dng} dominates and $\Delta n_g<0$, with a minimum near $h\approx0.9$~$\mu$m. Toward lower heights, $\Delta n_g$ increases steeply, changes sign near $h\approx610$~nm, and becomes positive for WG4. Here, ``height'' refers to the interpolated geometry series of the fabricated array, in which the widths co-vary with the height (Table~S1). The fringe period diverges at the ZGB condition, so the magnitude alone cannot reveal on which side of the ZGB a waveguide lies. For example, WG2 and WG4 have similar $|\Delta n_g|$ but opposite signs.

\begin{table}[htbp]
\centering
\caption{Chirp analysis of the polarization-beating fringes at $\lambda=1550$~nm. $C$ is the measured chirp rate [Fig.~\ref{fig:beating}(d)] and $C_0=2\Delta\lambda_P/\lambda$ is the chirp expected for a dispersionless $\Delta n_g$. The sign of $\Delta n_g$ is taken from simulation, and $\partial\Delta n_g/\partial\lambda$ follows from Eq.~\ref{eq:chirp}. }
\label{tab:chirp}
\begin{tabular}{ccccccc}
\hline
WG & $h$ (nm) & $\Delta\lambda_P$ (nm) & $\Delta n_g$ ($10^{-2}$) & $C$ & $C_0$ & $\partial\Delta n_g/\partial\lambda$ ($10^{-5}$~nm$^{-1}$)\\
\hline
2 & 1000 & 17.9 & $-2.04$& $+0.01$ & 0.023 & $-1.5$\\
3 & 750  & 16.7& $-2.19$& $+0.04$ & 0.022 & $+2.4$\\
4 & 530  & 20.1& $+1.82$& $-0.09$ & 0.026 & $+11$\\
\hline
\end{tabular}
\end{table}

The fringe chirp provides experimental evidence for the sign change. Because $|\Delta n_g|$ depends on wavelength, the fringe period varies across the scan [Fig.~\ref{fig:beating}(d)]. Differentiating Eq.~\ref{eq:period} gives the chirp rate
\begin{equation}
C\equiv\frac{d\Delta\lambda_P}{d\lambda}=\underbrace{\frac{2\Delta\lambda_P}{\lambda}}_{C_0}-\frac{\Delta\lambda_P}{|\Delta n_g|}\frac{d|\Delta n_g|}{d\lambda}.
\label{eq:chirp}
\end{equation}
The first term, $C_0\approx0.02$--$0.03$, is the chirp expected for a dispersionless group birefringence. The second term contains the dispersion of $|\Delta n_g|$. Thus $C<C_0$ indicates that $|\Delta n_g|$ increases with wavelength, and $C>C_0$ indicates that it decreases. The measured chirp rates are $C=+0.01$ (WG2), $+0.04$ (WG3), and $-0.09$ (WG4) (Table~\ref{tab:chirp}). WG3 is the only waveguide with $C>C_0$, so its $|\Delta n_g|$ decreases with wavelength. WG2 and especially WG4 have $C<C_0$, so their $|\Delta n_g|$ increases with wavelength. The resulting group-birefringence dispersion is largest for WG4, with $\partial\Delta n_g/\partial\lambda\approx1\times10^{-4}$~nm$^{-1}$.

The measured dispersions can be compared directly with the height dependence of the simulated $\Delta n_g$. If material dispersion is neglected, Maxwell's equations are scale invariant, so increasing the wavelength is equivalent to shrinking the cross-section~\cite{Snyder1983}. Because the height dominates the modal properties of these flat waveguides, it follows that $\partial\Delta n_g/\partial\lambda\approx-(h/\lambda)\,\partial\Delta n_g/\partial h$ (Supplement 1, Section S6). The signs in Table~\ref{tab:chirp} agree with this relation for all three waveguides. For WG2, which lies just above the minimum of $\Delta n_g(h)$, $\Delta n_g$ becomes more negative with increasing wavelength. For WG3, which lies on the descending branch, $\Delta n_g$ moves toward zero. For WG4, which lies on the steep branch below the ZGB height, $\Delta n_g$ moves away from zero. The magnitudes also follow the slopes of the simulated curve in Fig.~\ref{fig:beating}(c): the dispersion of WG4 exceeds those of WG2 and WG3 by about an order of magnitude. 

The key observation is the comparison between WG3 and WG4. The measured $|\Delta n_g|$ decreases with wavelength for WG3 and increases with wavelength for WG4. By the scale-invariance relation, $|\Delta n_g|$ therefore increases with $h$ at WG3 and decreases with $h$ at WG4, so $|\Delta n_g|$ must have a minimum between these two heights. If $\Delta n_g$ kept the same sign over this interval, its magnitude would vary monotonically wherever $\Delta n_g$ itself does. The simulations predict that $\Delta n_g$ varies monotonically between the two heights. An interior minimum of $|\Delta n_g|$ is then possible only if $\Delta n_g$ changes sign there. The opposite chirp trends of WG3 and WG4 thus provide experimental evidence for this minimum, and together with the simulated monotonicity they show that the array straddles the ZGB condition. Without the monotonicity, a $\Delta n_g$ that approaches zero without crossing it would produce the same trends. This alternative could be excluded experimentally by measuring the sign of $\Delta n_g$ directly (Section~\ref{sec:discussion}). The interpolation places the ZGB condition at $h\approx610$~nm for $\lambda=1550$~nm.

For WG4, the measured fringe period (about 20~nm) exceeds the value simulated for the nominal geometry (12.5~nm). Close to the ZGB condition, $\Delta\lambda_P$ is highly sensitive to both the cross-section and the optical constants of YIG. The discrepancy can be removed either by increasing the waveguide height by 25~nm (5\%) or by increasing the refractive index of YIG by 0.03. Three contributions are plausible, and the present data cannot separate them. First, the polarization beating averages over the entire 6.56-mm propagation length, whereas the AFM profile samples a single position, so longitudinal nonuniformity of the height affects the comparison. Second, the refractive index of the LPE-grown film may differ from that of bulk YIG, for example because of flux-related impurities. Third, the simulations use the bulk dispersion of YIG~\cite{Huang1982}, whereas the dispersion of the LPE film may differ. Because TE$_0$ and TM$_0$ are confined differently in YIG, a different material dispersion changes their group indices unequally and therefore shifts $\Delta n_g$
directly. This effect is not included in the simulated uncertainty band of Fig.~\ref{fig:beating}(c), which covers only an index offset. Independent measurements of the film dispersion, for example by spectroscopic ellipsometry or prism coupling across the telecom band, and of the height at several positions along the waveguide would distinguish these contributions. Conversely, the same sensitivity makes polarization beating near the ZGB condition a precise, nondestructive probe of the combined geometric and material parameters of the waveguide.

\begin{figure}[htbp]
\centering
\includegraphics[width=0.95\linewidth]{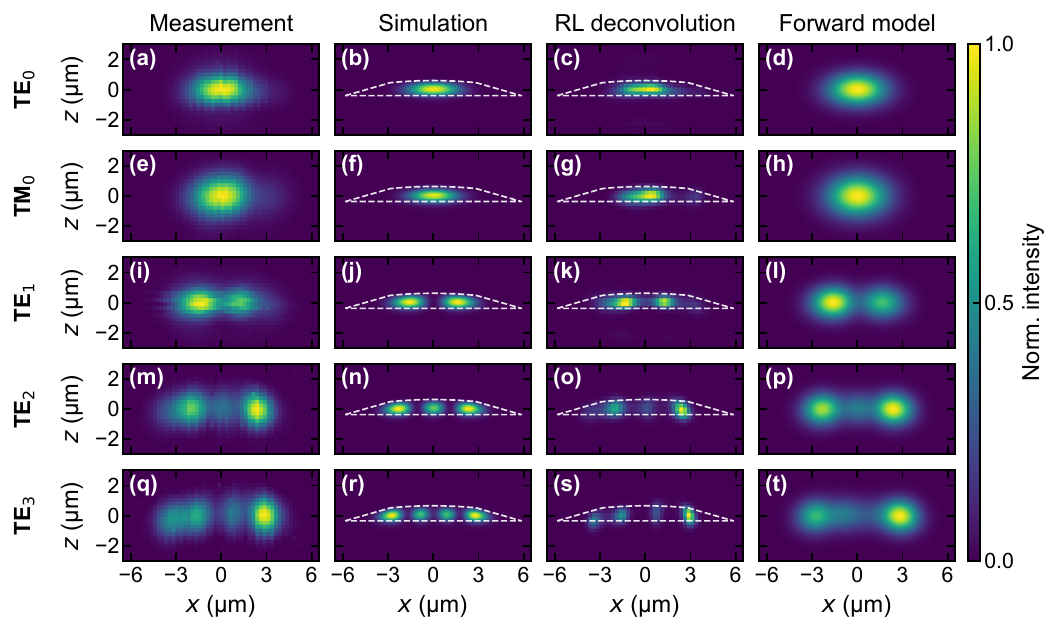}
\caption{Spatially resolved mode profiles of WG4 ($h=0.53$~$\mu$m). Rows show the TE$_0$, TM$_0$, TE$_1$, TE$_2$, and TE$_3$ modes. Columns show, from left to right: (a,e,i,m,q) measured intensity maps, (b,f,j,n,r) simulated mode intensities, (c,g,k,o,s) RL deconvolutions of the measured maps, and (d,h,l,p,t) forward models, in which the simulated intensity is convolved with the fitted lensed-fiber probe. Each map is normalized to its maximum.}
\label{fig:maps}
\end{figure}

\begin{figure}[htbp]
\centering
\includegraphics[width=0.95\linewidth]{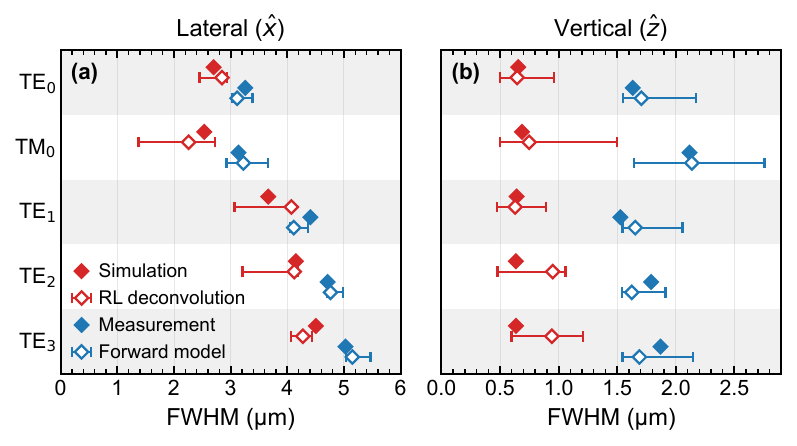}
\caption{Mode sizes of WG4. (a) Lateral and (b) vertical full width at half maximum (FWHM) of the TE$_0$, TM$_0$, and TE$_1$--TE$_3$ modes. Filled diamonds denote simulated (red) and directly measured (blue) values. Open diamonds denote the RL deconvolution (red) and the forward model (blue). Error bars span the variation obtained for the uncertainties in probe size and defocus and, for the RL deconvolution, the choice of the iteration stopping point (Supplement 1, Section S4).}
\label{fig:sizes}
\end{figure}

\subsection{Spatial mode profiles}\label{sec:profiles}
The polarization beating probes only the fundamental modes. To verify the higher-order modes predicted in Fig.~\ref{fig:modes}(b), we recorded spatially resolved maps at the output facet of WG4 (Fig.~\ref{fig:maps}). By adjusting the input polarization and displacing the input fiber laterally, we selectively excited the TE$_0$, TM$_0$, and TE$_1$ to TE$_3$ modes. We identify each mode by its number of lateral lobes, which matches the simulated profiles [Fig.~\ref{fig:maps}(b,f,j,n,r)]. The unequal lobe intensities of the higher-order modes result from the asymmetric excitation by the laterally displaced input fiber, which also excites neighboring modes weakly. The vertical broadening of the measured TM$_0$ map is caused by a larger defocus of the probe during this scan and is accounted for in the analysis.

The measured maps are broadened by the finite probe size. The forward models [Fig.~\ref{fig:maps}(d,h,l,p,t)] reproduce the measured maps closely, with the defocus as the only adjustable probe parameter. The RL deconvolutions [Fig.~\ref{fig:maps}(c,g,k,o,s)] recover the lobe structure of the simulated modes. Figure~\ref{fig:sizes} summarizes the mode sizes. In the lateral direction, the deconvolved FWHM agrees with the simulated values within about 10\% for all modes, which is comparable to the uncertainty of the reconstruction arising from the probe size, defocus, and RL stopping point. In the vertical direction, the simulated mode size (about 0.65~$\mu$m) is much smaller than the probe ($2w_0=2.54$~$\mu$m). The measured maps are therefore dominated by the probe response, and the deconvolution recovers vertical sizes of 0.65--0.95~$\mu$m, with correspondingly larger uncertainty. Within these limits, the inverse and forward analyses are mutually consistent and agree with the simulated mode profiles.

The selected low-order modes thus propagate over the full 6.56-mm length without being converted into other modes. This supports the conclusion from the polarization beating that intermodal and TE--TM coupling along the straight waveguides is weak.

\section{Discussion and outlook}\label{sec:discussion}
The measurements and simulations above show that a single geometric parameter, the waveguide height, sets both the phase and the group birefringence of the fabricated waveguides. In this section we generalize these results to arbitrary cross-sections (Section~\ref{sec:maps}). We then examine what $\Delta n$ and $\Delta n_g$ imply for the two optomagnonic configurations introduced in Section~1: traveling-wave TE--TM conversion by magnons (Section~\ref{sec:QPM}) and triple-resonant FP cavities (Section~\ref{sec:cavity}).

\subsection{Birefringence maps and design regimes}\label{sec:maps}

\begin{figure}[htbp]
\centering
\includegraphics[width=0.95\linewidth]{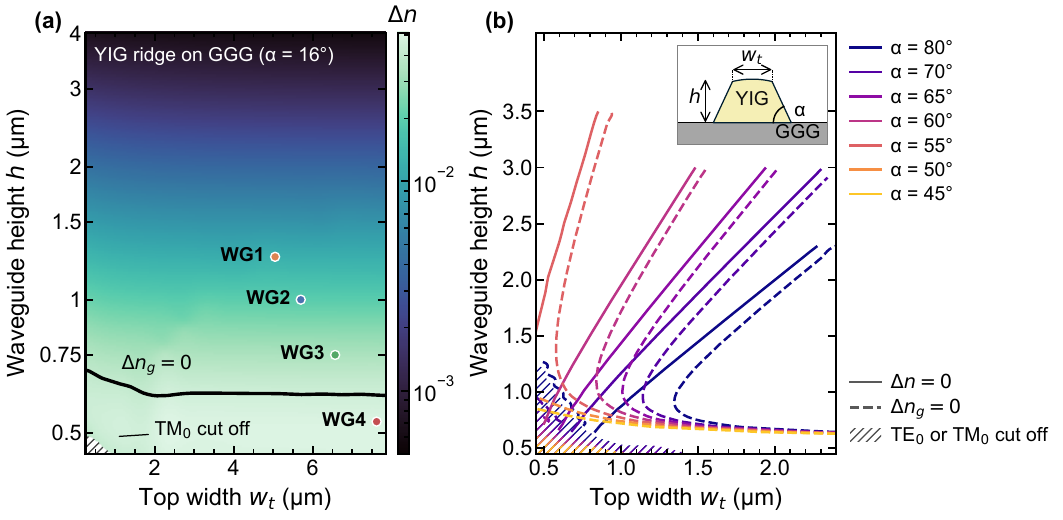}
\caption{Simulated birefringence of the fundamental TE$_0$ and TM$_0$ modes at $\lambda=1550$~nm versus waveguide height $h$ and top width $w_t$. (a) Phase birefringence $\Delta n$ (logarithmic color scale) for the wet-etched trapezoidal cross-section with a sidewall angle of $\alpha=16^\circ$, as in the fabricated waveguides. The height axis is logarithmic. The black line is the ZGB contour ($\Delta n_g=0$), and the symbols mark WG1--WG4. (b) Contours of zero phase birefringence ($\Delta n=0$, solid lines) and zero group birefringence ($\Delta n_g=0$, dashed lines) for sidewall angles of $45^\circ$--$80^\circ$. The inset defines the geometry. In both panels, the sagitta of the rounded top is $s=0.026\,w_t$, and hatched areas mark geometries in which TM$_0$ (or TE$_0$) is not guided.}
\label{fig:maps2D}
\end{figure}

Figure~\ref{fig:maps2D}(a) extends the simulations of Fig.~\ref{fig:modes}(d) to a two-dimensional range of heights and top widths for the wet-etched profile ($\alpha=16^\circ$). The sagitta of the rounded top was scaled with the top width as $s=k\,w_t$, with $k\approx0.026$ obtained from a proportional fit to the AFM data of WG1--WG4 ($s/w_t=0.024$--0.028; Supplement 1, Section S2). The phase birefringence is positive everywhere and depends only weakly on the top width. It decreases monotonically with height, from about $5\times10^{-2}$ just above the TM$_0$ cutoff to about $5\times10^{-4}$ at $h=4$~$\mu$m. The ZGB contour runs almost parallel to the width axis at $h\approx0.6$~$\mu$m, rising slightly for the narrowest ridges, and separates WG4 from WG1--WG3. This confirms that the sign change of $\Delta n_g$ inferred from the chirp analysis (Section~\ref{sec:beating}) is a robust feature of the wet-etched geometry and does not depend on the precise widths of the fabricated waveguides. Along the ZGB contour, $\Delta n$ remains of order $10^{-2}$. With shallow sidewalls, the group birefringence can therefore be eliminated, but the phase birefringence cannot.

Beyond the present process, the sidewall angle is the decisive design parameter because it determines which polarization regimes are accessible [Fig.~\ref{fig:maps2D}(b)]. For each sidewall angle, the $\Delta n=0$ condition traces an approximately straight line in the $(w_t,h)$ plane. All of these lines correspond to an aspect ratio $\Gamma=h/\bar w\approx1$, where $\bar w=(w_t+w_b)/2$ is the mean width and $w_b=w_t+2(h-s)\cot\alpha$. In other words, the phase birefringence vanishes when the trapezoid is, on average, as wide as it is high. For $s\ll h$, the condition $\Gamma=1$ gives $h\approx w_t/(1-\cot\alpha)$. The contours therefore steepen as $\alpha$ decreases and no solution exists for $\alpha\leq45^\circ$, because the sidewalls alone then make the mean width exceed the height. Within the simulated range, no $\Delta n=0$ contour appears above cutoff for $\alpha\lesssim50^\circ$. Phase birefringence thus cannot be removed with shallow, wet-etched sidewalls, and steep sidewalls are required.

The $\Delta n_g=0$ contours have two branches that meet at a minimum top width, which decreases with decreasing $\alpha$. The upper branch runs parallel to the corresponding $\Delta n=0$ contour, displaced by only about 0.1~$\mu$m in top width. This proximity follows from scale invariance. If material dispersion is neglected, Eq.~\ref{eq:dng} can be written as $\Delta n_g=\Delta n+\sum_i x_i\,\partial\Delta n/\partial x_i$, where the sum runs over all cross-sectional dimensions $x_i$ (Supplement 1, Section S6). The second term measures how $\Delta n$ changes when the cross-section is scaled uniformly at fixed shape. If $\Delta n$ depended only on the shape, the two contours would coincide. Their small displacement shows that this residual size dependence is weak for large cross-sections. Toward the TM$_0$ cutoff, the size dependence becomes strong and the two contours diverge. The lower branch of the ZGB contour then approaches a common height of $h\approx0.6$~$\mu$m for all sidewall angles, which is the regime of the present waveguides. A third, small $\Delta n_g=0$ contour appears at the lower end of each $\Delta n=0$ line, where $\Gamma\gtrsim1$. It borders the TE$_0$ cutoff and is of limited practical relevance.

The maps divide the parameter space into four design regimes:
\begin{itemize}
\item[(i)] \emph{Finite $\Delta n$ and $\Delta n_g$.} This regime covers most of the parameter space. TE and TM modes differ in both phase and group velocity, which suppresses polarization crosstalk in passive routing sections.
\item[(ii)] \emph{Finite $\Delta n$, vanishing $\Delta n_g$.} This regime lies near $h\approx0.6$~$\mu$m, close to the TM$_0$ cutoff, for all sidewall angles, and is straddled by the fabricated waveguides. TE and TM wave packets propagate without walk-off, and their phase retardation is constant over a broad band, while the finite $\Delta n$ still suppresses polarization crosstalk. This enables broadband and pulsed polarization-diverse operation. It also enables spectrally uniform optomagnonic FP cavities (Section~\ref{sec:cavity}), provided that the TE--TM momentum mismatch is supplied externally, for example by quasi-phase matching (Section~\ref{sec:QPM}).
\item[(iii)] \emph{Vanishing $\Delta n$, finite $\Delta n_g$.} This regime requires $\Gamma\approx1$ and $\alpha\gtrsim50^\circ$. TE and TM modes are phase matched, which enables efficient magneto-optical TE--TM conversion~\cite{Wolfe1987, Dotsch2005}, but only within a narrow band around the design wavelength. This regime is also suited to optomagnonic FP cavities designed for a single triple resonance driven by a uniform magnon mode. Strictly, energy and momentum conservation then require a small residual birefringence, $\Delta n\approx\bar n_g\Omega/\omega$, of order $10^{-4}$ for magnon frequencies $\Omega/2\pi$ of a few GHz, rather than exactly $\Delta n=0$.
\item[(iv)] \emph{Vanishing $\Delta n$ and $\Delta n_g$.} This regime is found in the narrow strip between the $\Delta n=0$ contour and the upper branch of the $\Delta n_g=0$ contour. TE and TM modes remain phase matched and propagate without walk-off over a broad band. This combination enables broadband magneto-optical TE--TM conversion and cavities with a small TE--TM splitting that is uniform across many FSRs, without the need for quasi-phase matching.
\end{itemize}

\subsection{Phase matching of magnon-mediated TE--TM conversion}\label{sec:QPM}

In a magnetized waveguide, a magnon converts TE photons into TM photons through the Faraday component of the precessing magnetization along the propagation direction. Momentum conservation requires the magnon wavevector to equal the TE--TM mismatch, $q=\Delta\beta=2\pi\Delta n/\lambda$~\cite{Stancil1991}. For the present waveguides, $\Delta n=1.2$--$4.9\times10^{-2}$ corresponds to magnon wavelengths equal to the polarization beat lengths $L_B=\lambda/\Delta n=32$--130~$\mu$m. In principle, therefore, the waveguide geometry selects the magnon wavevector that mediates traveling-wave optomagnonic scattering.

In practice, the interaction is weak and phase matching must be maintained over millimeter lengths. The coupling coefficient per unit length is $\kappa\approx\xi\,\theta_F\,\delta_m$, where $\theta_F\approx175^\circ$/cm is the saturation Faraday rotation of YIG at 1550~nm~\cite{Dotsch2005}, $\delta_m$ is the magnon precession amplitude relative to the saturation magnetization, and $\xi\lesssim0.5$ accounts for the field overlap and the spatial form of the magnon. For $\delta_m=10^{-2}$, $\kappa\approx1.5$~rad/m. Even a perfectly phase-matched interaction over the full length $L=6.56$~mm then yields a TE--TM power conversion efficiency of only $\eta\approx(\kappa L)^2\approx10^{-4}$ (Supplement 1, Section S7). Without phase matching, the conversion saturates after one coherence length $L_B/2$, giving $\eta\approx(2\kappa/\Delta\beta)^2\approx2\times10^{-10}$--$4\times10^{-9}$ for $\Delta n=4.9$--$1.2\times10^{-2}$. Simply relying on a uniform magnon mode, as in a conventional ferromagnetic resonance (FMR) experiment, is therefore not viable for these waveguides. Launching a free spin wave with $q=\Delta\beta$ from a single antenna is also problematic. In thin, patterned YIG, its decay length is typically sub-millimeter to a few millimeters~\cite{Serga2010, Chumak2015, Qin2018}, and any height variation along the waveguide detunes the phase matching.

We propose to solve this with quasi-phase matching (QPM) by a periodic microwave transducer. A meander or interdigital antenna with period $\Lambda=L_B$ is placed along, or on top of, the ridge. It drives the magnetization locally along the entire interaction length with an alternating phase every half period, and so supplies the missing wavevector $2\pi/\Lambda=\Delta\beta$ without requiring long-range spin-wave propagation. This is the same principle that Tien \textit{et al.} used with a serpentine circuit to phase-match TE--TM conversion in garnet film waveguides~\cite{Tien1972}. For the present waveguides, $\Lambda=32$--130~$\mu$m is easily defined by optical lithography. In this configuration, the antenna period sets the magnon wavevector and the static bias field sets the magnon frequency, so the momentum and energy conditions can be satisfied independently.

Two factors determine the practical design. First, the QPM acceptance is set by the interaction length $L_{\mathrm{int}}$. Efficient conversion requires the deviation of the birefringence from the QPM condition to satisfy $|\delta(\Delta n)|=|\Delta n-\lambda/\Lambda|\lesssim0.44\,\lambda/L_{\mathrm{int}}$. Near $h=0.6$~$\mu$m, $\Delta n$ changes by about $7\times10^{-5}$ per nanometer of height [Fig.~\ref{fig:modes}(d)]. For $L_{\mathrm{int}}=6.56$~mm, the tolerance is therefore only $\pm1.5$~nm in height. For $L_{\mathrm{int}}\approx1$~mm, comparable to the spin-wave decay length, it relaxes to about $\pm10$~nm. Away from the ZGB condition, a residual mismatch can additionally be compensated by tuning the wavelength, because $\partial\Delta\beta/\partial\lambda=-2\pi\Delta n_g/\lambda^2$. For WG1--WG3, where $|\Delta n_g|\approx2\times10^{-2}$ and $\Delta n$ changes by about $4\times10^{-5}$ per nanometer of height [Fig.~\ref{fig:modes}(d)], a 10-nm height error is compensated by a wavelength shift of about 30~nm. Second, the optical phase-matching bandwidth, $\Delta\lambda_{\mathrm{PM}}\approx0.89\,\lambda^2/(|\Delta n_g|L_{\mathrm{int}})$, is again governed by the group birefringence. For $L_{\mathrm{int}}=L$, it follows from Eq.~\ref{eq:period} that $\Delta\lambda_{\mathrm{PM}}\approx0.89\,\Delta\lambda_P$, about 16~nm for $|\Delta n_g|\approx2\times10^{-2}$. The phase-matching bandwidth of a full-length QPM converter can therefore be read directly from the measured polarization-beating period. At the ZGB condition, the bandwidth is limited only by the differential group-velocity dispersion (GVD) and broadens to about 110~nm (Supplement 1, Section S7). A single antenna period could therefore phase-match TE--TM conversion across the telecom C and L bands. Conversely, because $\partial\Delta\beta/\partial\lambda$ vanishes at the ZGB condition, tuning the wavelength can no longer compensate for fabrication errors in $\Delta n$.

A short QPM section ($L_{\mathrm{int}}\approx1$~mm) is therefore the most practical configuration. Its efficiency per pass is only $\sim10^{-6}$ for $\delta_m=10^{-2}$, so it should be placed inside an FP cavity in which both polarizations are resonant. The cavity multiplies the interaction length by the number of round trips, of order $\mathcal{F}/\pi$ for a finesse $\mathcal{F}$, and enhances the conversion efficiency accordingly. Because the standing optical waves contain both co- and counter-propagating components, the magnon with $q=\Delta\beta\ll2\beta$ couples only the co-propagating TE and TM components, so the QPM condition carries over directly to the cavity. In the longer term, regime (iv) of Fig.~\ref{fig:maps2D}(b) removes the need for a periodic transducer altogether. There, $|\Delta n|\lesssim0.44\,\lambda/L$ allows a uniform FMR mode, driven by a conventional coplanar waveguide, to couple TE and TM modes over the full waveguide length, provided that steep sidewalls can be fabricated with nanometer precision.

\subsection{Spectrally uniform triple resonance in Fabry--P\'erot waveguide cavities}\label{sec:cavity}
In triple-resonant optomagnonic FP cavities~\cite{Zhu2020}, the group birefringence determines how the TE--TM splitting varies across the longitudinal modes. For a cavity of length $L$, the splitting changes from one longitudinal order to the next by
\begin{equation}
\delta\nu \simeq -\mathrm{FSR}\,\frac{\Delta n_g}{\bar n_g},\qquad \mathrm{FSR}=\frac{c}{2\bar n_g L},
\label{eq:walk}
\end{equation}
where $\bar n_g$ is the mean group index of the two modes and $c$ is the speed of light in vacuum. The minus sign reflects that the TE resonances are spaced more closely than the TM resonances when $\Delta n_g>0$. For the present waveguides ($L=6.56$~mm, FSR~$\approx10$~GHz, $|\Delta n_g|\approx2\times10^{-2}$), $|\delta\nu|\approx90$~MHz per longitudinal order. This exceeds both the magnon linewidth of YIG and the optical linewidth of a cavity limited by the intrinsic absorption of YIG ($\kappa_c/2\pi\approx60$~MHz for 0.13~dB/cm). A magnon of fixed frequency can therefore be triple-resonant with only one TE--TM mode pair.

At the ZGB wavelength $\lambda_{\mathrm{ZGB}}$, the linear walk-off vanishes. We denote the corresponding optical angular frequency by $\omega_0=2\pi c/\lambda_{\mathrm{ZGB}}$, so that $\Delta n_g(\omega_0)=0$. The residual variation of the splitting is then of second order and is set by the differential GVD, $\Delta\beta_2=\beta_{2,\mathrm{TE}}-\beta_{2,\mathrm{TM}}$, where $\beta_2=\partial^2\beta/\partial\omega^2$ and $\omega$ is the optical angular frequency. This variation grows quadratically with the frequency offset from the ZGB point as $c\,|\Delta\beta_2|(\omega-\omega_0)^2/(2\bar n_g)$ (Supplement 1, Section S8). The simulations give normal dispersion for both fundamental modes at the ZGB condition, with $\beta_{2,\mathrm{TE}}\approx534$~ps$^2$\,km$^{-1}$ and $\beta_{2,\mathrm{TM}}\approx980$~ps$^2$\,km$^{-1}$. Hence $\Delta\beta_2\approx-446$~ps$^2$\,km$^{-1}$, which corresponds to $\partial\Delta n_g/\partial\lambda\approx1.1\times10^{-4}$~nm$^{-1}$, in agreement with the group-birefringence dispersion measured for WG4 (Table~\ref{tab:chirp}). For an optical linewidth at the intrinsic-absorption limit, $\kappa_c/2\pi\approx60$~MHz, the splitting stays within one linewidth over a bandwidth of about 1.14~THz (9~nm). More than 100 longitudinal TE--TM mode pairs would then be triple-resonant simultaneously, compared with a single pair for $|\Delta n_g|\approx2\times10^{-2}$. Such a cavity could be driven by an optical frequency comb with a tooth spacing equal to the FSR, which would multiplex microwave-to-optical conversion over many channels~\cite{Yang2025, Thorpe2008}.

When the cavity is pumped by a comb, the GVD of the pumped mode imposes a second limit, because the cavity resonances detune quadratically from the equidistant comb teeth [Supplement 1, Eq.~(S22)]. Pumping the TE$_0$ mode is preferable, because its GVD is about half that of TM$_0$. The comb then stays within one linewidth of the TE$_0$ resonances over about 1.05~THz, comparable to the 1.14-THz triple-resonance bandwidth. TM$_0$ pumping would reduce this to about 0.8~THz. Comb overlap therefore does not substantially reduce the number of usable mode pairs.

Two practical considerations follow. First, the ZGB condition is steep in geometry. Near $h=610$~nm, $\Delta n_g$ changes by about $3\times10^{-4}$ per nanometer of height [Fig.~\ref{fig:beating}(c)], so a fixed operating wavelength would require height control at the nanometer level. Scale invariance, however, implies that $\lambda_{\mathrm{ZGB}}$ shifts by approximately $\lambda/h\approx2.5$~nm per nanometer of height. A height deviation of $\pm20$~nm, comparable to the discrepancy found for WG4, can therefore be compensated by operating at a wavelength shifted by about $\pm50$~nm, well within the tuning range of telecom lasers. The ZGB condition is thus best regarded as a zero-group-birefringence wavelength, analogous to the zero-dispersion wavelength of optical fibers: the geometry sets it coarsely, and the choice of operating wavelength fine-tunes it. Second, the estimated propagation loss of about 10~dB/cm, corresponding to a power attenuation coefficient $\alpha_{\mathrm{loss}}\approx2.3$~cm$^{-1}$, limits the intrinsic quality factor to $Q_i=2\pi\bar n_g/(\lambda\alpha_{\mathrm{loss}})\approx4\times10^4$. The corresponding optical linewidths of several GHz approach the FSR. The advantages of the ZGB condition, and the cavity enhancement of the QPM scheme of Section~\ref{sec:QPM}, are therefore realized only when the loss approaches the intrinsic absorption of YIG ($Q_i\approx3\times10^6$ at 0.13~dB/cm).

\subsection{Outlook}
Several directions follow from this work.
\begin{itemize}
\item \emph{Propagation loss.} Reducing the loss is the most important next step. The top-surface roughness (2.5--4~nm) is modest, so the sidewalls, the rounded top, and intermodal scattering in these strongly multimode waveguides are the likely dominant loss channels. Possible remedies include anisotropic or smoothing etch processes, post-fabrication annealing, a low-index cladding, and single-mode or adiabatically tapered geometries.
\item \emph{Sidewall angle.} Steeper sidewalls obtained by anisotropic etching would also give access to the $\Delta n=0$ regimes (iii) and (iv), which require $\alpha\gtrsim50^\circ$.
\item \emph{Coupling and bends.} The facet coupling loss can be reduced with spot-size converters or with lensed fibers matched to the vertical mode size. Bending losses of single-mode YIG waveguides remain to be characterized; they set the minimum bend radius and hence the footprint of more complex routing circuits.
\item \emph{Sign of $\Delta n_g$.} Here we infer the sign from the chirp and the simulations. It could be measured directly by placing a birefringent reference element of known sign in series with the waveguide. Because the beating period diverges at the ZGB condition, polarization beating also offers a sensitive in-line monitor of geometric uniformity and of magnetization- or temperature-induced birefringence.
\item \emph{Other materials.} The design maps and the measurement methodology are not specific to GGG. They can be transferred directly to alternative diamagnetic garnet substrates that preserve the low damping of YIG at millikelvin temperatures~\cite{Serha2025, Serha2026, Guguschev2026, Abrao2025}, and to magneto-optically enhanced garnets such as Ce:YIG~\cite{Onbasli2016, Hyun2025}, Bi:YIG~\cite{Jesenska2016, Das2023}, and LuBiIG~\cite{Dransfield2026}. Their larger Faraday rotation would increase the coupling coefficient $\kappa$ of Section~\ref{sec:QPM} by more than an order of magnitude, at the cost of higher optical absorption.
\item \emph{Magnetic field.} An in-plane or out-of-plane magnetic field adds a nonreciprocal and magnetically tunable contribution to the birefringence. This field-dependent contribution is the starting point for combining the geometric control demonstrated here with magnon-driven functionality, including the QPM converter proposed above, in integrated YIG photonic circuits~\cite{Zhu2022, Pintus2025}.
\end{itemize}

\section{Conclusion}
We have fabricated YIG ridge waveguides on GGG with systematically varied cross-sections by single-step wet etching and characterized their optical properties at telecom wavelengths. The strongly flattened cross-sections produce multimode guiding, with 7--27 guided modes, and a large geometric phase birefringence of $1.2$--$4.9\times10^{-2}$. Low-order TE and TM modes can be excited selectively and maintain their profiles over 6.56~mm, as confirmed by spatially resolved mode imaging with deconvolution of the probe response. Polarization beating spectroscopy yields group birefringence magnitudes of $1.5$--$2.2\times10^{-2}$ in agreement with finite-element simulations. The chirp of the beating fringes reveals the group-birefringence dispersion and shows that the waveguides straddle a zero-group-birefringence condition near a height of 610~nm, which the simulated birefringence maps show to be a robust feature of the wet-etched geometry. At this condition, the TE and TM resonance combs of a Fabry--P\'erot waveguide cavity become parallel, so that the triple-resonance condition can be fulfilled simultaneously for many longitudinal mode pairs once the propagation loss approaches the intrinsic absorption of YIG. The maps further show that eliminating the phase birefringence requires sidewall angles above about $50^\circ$, and we propose quasi-phase matching with a periodic microwave antenna as a practical route to magnon-mediated TE--TM conversion in birefringent waveguides. These results provide a quantitative design framework for polarization-maintaining routing, spectrally uniform optomagnonic cavities, and frequency-multiplexed microwave-to-optical transduction in integrated YIG photonics.

\section*{Funding}
Research Council of Finland (357211, 359125); InstituteQ; Wihuri Foundation.

\section*{Acknowledgment}
We acknowledge the provision of facilities by Aalto University at the OtaNano--Nanomicroscopy Center (Aalto-NMC) and the Micronova Nanofabrication Centre.

\section*{Disclosures}
The authors declare no conflicts of interest.

\section*{Data availability}
Data underlying the results presented in this paper are not publicly available at this time but may be obtained from the authors upon reasonable request. 

\section*{Supplemental document}
See Supplement 1 for supporting content.

\bibliographystyle{unsrt}
\bibliography{References-new}

\clearpage
\setcounter{section}{0}
\setcounter{figure}{0}
\setcounter{table}{0}
\setcounter{equation}{0}
\renewcommand{\thesection}{S\arabic{section}}
\renewcommand{\thefigure}{S\arabic{figure}}
\renewcommand{\thetable}{S\arabic{table}}
\renewcommand{\theequation}{S\arabic{equation}}

\begin{center}
{\Large\bfseries Tailoring group birefringence in yttrium iron garnet ridge waveguides for integrated optomagnonics: supplemental document\par}
\end{center}

\begin{abstract}
This document provides the fabrication details (S1), the parameterized waveguide geometries and numerical model (S2), the Fabry--P\'erot analysis of waveguide length and propagation loss (S3), the characterization of the lensed-fiber probe and the mode-reconstruction procedure (S4), the analysis of polarization hybridization in WG1 (S5), the analysis of the polarization-beating chirp (S6), the phase matching of magnon-mediated TE--TM conversion (S7), and the group-velocity dispersion near the zero-group-birefringence (ZGB) condition (S8).
\end{abstract}

\section{Waveguide fabrication}\label{S:sec:fab}
The YIG ridge waveguides were fabricated as follows.
\begin{enumerate}
    \item Ultrasonic cleaning of commercially available YIG/GGG(111) chips (YIG thickness 4.91~$\mu$m, chip size $10\times10$~mm$^2$) in acetone and isopropyl alcohol (15~min).
    \item RF magnetron sputtering of a 250-nm-thick \ce{SiO2} hard mask.
    \item Spin coating of a 200-nm-thick negative-tone resist (AR-N~7520) and soft bake at 90~$^\circ$C for 2~min.
    \item Electron-beam evaporation of a 20-nm-thick Al charge-dissipation layer.
    \item Electron-beam lithography of 8-mm-long stripes with nominal widths of 5, 4, 3, 2, and 1~$\mu$m (WG1--WG5).
    \item Removal of the Al layer in AZ~351B developer diluted 1:10 in deionized (DI) water.
    \item Development in AR~300-47 for 2~min and rinsing in DI water.
    \item Post-bake at 85~$^\circ$C for 1~min.
    \item Oxygen-plasma descum for 12~s.
    \item Reactive ion etching of the \ce{SiO2} mask in an \ce{Ar}/\ce{CHF3} plasma.
    \item Resist removal in AR~300-73 for 5~min.
    \item Wet etching of YIG in 85\% phosphoric acid at 160~$^\circ$C for 14 min, followed by rinsing in DI water.

\end{enumerate}
The end facets were then prepared as follows.
\begin{enumerate}
    \item Spin coating of a 1-$\mu$m-thick photoresist (AZ 5214E) as a protection layer.
    \item Mechanical dicing of both ends of the chip.
    \item Mechanical polishing with progressively finer abrasives.
    \item Final polishing on a cloth plate with an alkaline (pH $= 10$) colloidal silica suspension containing particles with a diameter of 40~nm.
    \item Removal of the protection layer in acetone under ultrasonication.
    \item Final cleaning in piranha solution.
\end{enumerate}

\section{Waveguide geometry and numerical model}\label{S:sec:geom}
\begin{figure}[htbp]
\centering
\fbox{\includegraphics[width=.6\linewidth]{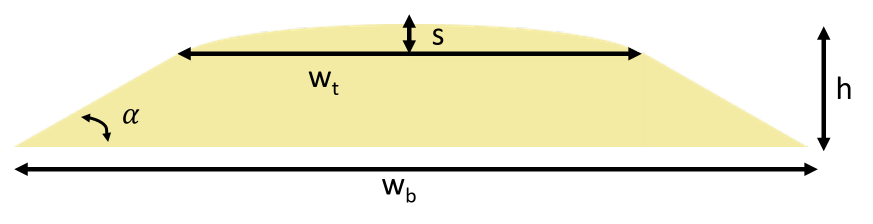}}
\caption{Parameterization of the waveguide cross-section used in the simulations: base width $w_b$, sidewall angle $\alpha$, top width $w_t$, height $h$, and sagitta $s$ of the rounded top.}
\label{S:fig:dim}
\end{figure}

The waveguide cross-sections were parameterized from the AFM height profiles of Fig.~3(a) of the main text. As shown in Fig.~\ref{S:fig:dim}, each cross-section is described by its base width $w_b$, sidewall angle $\alpha$ with respect to the substrate plane, top width $w_t$, height $h$, and sagitta $s$ of the rounded top. The resulting parameters are listed in Table~\ref{S:tab:dim}. WG5 has no flat top and is described by a circular segment.

\begin{table}[htbp]
\centering
\caption{\bf Waveguide dimensions obtained from AFM height profiles.}
\begin{tabular}{cccccc}
\hline
WG & $w_b$ ($\mu$m) & $\alpha$ ($^\circ$) & $w_t$ ($\mu$m) & $h$ ($\mu$m) & $s$ ($\mu$m) \\
\hline
1 & 12.76 & 16 & 5.05 & 1.25 & 0.12 \\
2 & 11.77 & 16 & 5.70 & 1.00 & 0.14 \\
3 & 10.69 & 15 & 6.57 & 0.75 & 0.17 \\
4 & 9.69  & 15 & 7.62 & 0.53 & 0.21 \\
5 & 8.62  & -- & --   & 0.26 & 0.26 \\
\hline
\end{tabular}
\label{S:tab:dim}
\end{table}

The simulated curves in Figs.~5(b) and 5(c) of the main text were computed for geometries interpolated between neighboring fabricated waveguides. The top width $w_t$ and the sagitta $s$ were interpolated linearly in $h$ between the values in Table~\ref{S:tab:dim} for heights from 500 to 1250~nm in steps of 50~nm, with linear extrapolation below WG4 ($h=530$~nm). The base width then follows from the geometry as $w_b=w_t+2(h-s)\cot\alpha$, with $\alpha$ taken from Table~\ref{S:tab:dim}. The values of $\Delta n_g$ computed for this series were interpolated with a cubic spline in $h$. The ZGB height of approximately 610~nm quoted in the main text refers to this geometry series, in which the widths co-vary with the height.

For the birefringence maps of Fig.~8 of the main text, $h$, $w_t$, and $\alpha$ are varied independently, so the sagitta must be prescribed separately. Table~\ref{S:tab:dim} shows that $s$ is approximately proportional to $w_t$, with $s/w_t=0.024$--0.028 for WG1--WG4. We therefore set $s=k\,w_t$ with $k\approx0.026$ for all geometries in Fig.~8(a) and 8(b).

Eigenmodes were computed with the electromagnetic waves, frequency domain module of COMSOL Multiphysics. The two-dimensional computational domain is 20.5~$\mu$m wide and consists of a 40-$\mu$m-thick GGG substrate region and a 10-$\mu$m-thick air region. It is surrounded on all four sides by 1.25-$\mu$m-thick perfectly matched layers (PMLs) terminated by perfect-electric-conductor boundaries. The domain was discretized with quadratic triangular edge elements with a maximum element size of 300~nm inside YIG. Reducing all element sizes by a factor of four changes $n_{\mathrm{eff}}$ by about $1\times10^{-4}$, and the relative tolerance of the eigenvalue solver is $10^{-6}$. The refractive indices of YIG and GGG were taken from Refs.~\cite{Huang1982, Wood1990}. Group indices were obtained by numerical differentiation of $n_{\mathrm{eff}}(\lambda)$ computed on a 10-nm wavelength grid.

\section{Fabry--P\'erot analysis of waveguide length and propagation loss}\label{S:sec:FP}
\begin{figure}[htbp]
\centering
\fbox{\includegraphics[width=.9\linewidth]{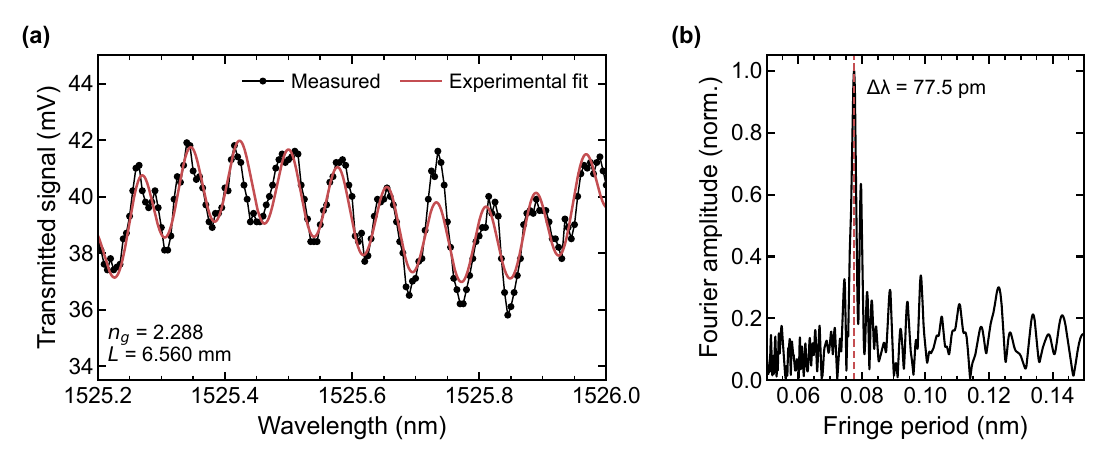}}
\caption{Fabry--P\'erot fringes in the TE transmission of WG2. (a) Measured transmitted signal (dots) and fit of Eq.~\ref{S:eq:Airy} (line). (b) Fourier amplitude of the normalized transmission versus fringe period. The dashed line marks the dominant peak at $\Delta\lambda_{\mathrm{FP}}=77.5$~pm, which corresponds to $L=6.56$~mm for the simulated TE$_0$ group index $n_g=2.288$.}
\label{S:fig:FP}
\end{figure}

The polished end facets turn each waveguide into a low-finesse Fabry--P\'erot (FP) cavity. This produces a periodic modulation of the transmission with a free spectral range
\begin{equation}
\Delta\lambda_{\mathrm{FP}} = \frac{\lambda^2}{2n_gL},
\label{S:eq:FSR}
\end{equation}
where $n_g$ is the group index of the excited mode and $L$ the waveguide length~\cite{Regener1985}. Figure~\ref{S:fig:FP}(a) shows the TE transmission of WG2 recorded with 5-pm steps around $\lambda_c=1525.6$~nm. The Fourier transform of the normalized transmission [Fig.~\ref{S:fig:FP}(b)] has a dominant peak at $\Delta\lambda_{\mathrm{FP}}=77.5\pm0.2$~pm. With the simulated TE$_0$ group index $n_g=2.288$, Eq.~\ref{S:eq:FSR} gives $L=6.56$~mm, in agreement with the length of 6.6~mm measured with a ruler.

The transmission was fitted with the Airy function of a lossy FP cavity multiplied by a slowly varying polynomial envelope~\cite{Regener1985, Taebi2008},
\begin{equation}
T(\lambda)=P(\lambda)\,\frac{1-\tilde{R}^2}{1-2\tilde{R}\cos\varphi +\tilde{R}^2},
\label{S:eq:Airy}
\end{equation}
with the round-trip phase
\begin{equation}
\varphi(\lambda)=4\pi n_g L\left(\frac{1}{\lambda}-\frac{1}{\lambda_c} \right) + \varphi_0
\end{equation}
and the envelope
\begin{equation}
P(\lambda)=c_0+c_1x +c_2x^2 +c_3x^3, \qquad x = \lambda-\lambda_c .
\end{equation}
Here, $\varphi_0$ is the fringe phase at $\lambda_c$, and $P(\lambda)$ accounts for slow variations of the coupling efficiency and residual background modulation where $c_i$ are polynomial fitting parameters . The effective reflectance $\tilde{R}=R\,e^{-\alpha L}$ combines the facet power reflectance $R$ and the single-pass power attenuation, with $\alpha$ the power attenuation coefficient. The fringe contrast $K=(T_{\max}-T_{\min})/(T_{\max}+T_{\min})=2\tilde R/(1+\tilde R^2)$ yields $\tilde{R}=0.0175$. With the Fresnel reflectance $R=[(n_{\mathrm{YIG}}-1)/(n_{\mathrm{YIG}}+1)]^2=0.141$ for $n_{\mathrm{YIG}}=2.20$, we obtain $\alpha L = 2.08$ and hence $\alpha\approx13.8$~dB/cm.

This value is an upper bound to the propagation loss. Several effects reduce the fringe contrast and therefore cause an overestimate: a facet reflectance below the Fresnel value due to imperfect polishing or facet tilt, the finite spectral resolution, and the incoherent superposition of fringes from weakly excited higher-order modes with different group indices~\cite{Regener1985, Feuchter1994}.

An independent estimate follows from the insertion loss,
\begin{equation}
\mathrm{IL}=\alpha L + L_{\mathrm{in}}+L_{\mathrm{out}},
\end{equation}
where $L_{\mathrm{in}}$ and $L_{\mathrm{out}}$ are the coupling losses at the input and output facets. Typical lensed-fiber coupling losses for high-index waveguides are 3--6~dB per facet~\cite{Boes2018, Zhu2023}. A Gaussian-overlap estimate supports this range. For the TE$_0$ mode of WG4 [lateral and vertical FWHM of about 2.7 and 0.65~$\mu$m, main text Fig.~7] and the lensed-fiber spot ($2w_0=2.54$~$\mu$m), the mode overlap is about 0.6 (2.1~dB). Adding the Fresnel loss of 0.66~dB gives about 2.8~dB per facet for ideal alignment. For WG2 (IL~$=18.6$~dB), this gives $\alpha\approx10$--20~dB/cm, which together with the FP bound yields 10--14~dB/cm. For WG4 (IL~$=14.9$~dB), it gives $\alpha\approx4$--14~dB/cm. These values are bounds rather than extracted values, because the coupling efficiency depends on the waveguide cross-section and was not measured independently. A cut-back or ring-resonator measurement would be needed for a direct determination.

\section{Lensed-fiber probe and mode reconstruction}\label{S:sec:probe}
\subsection{Lensed-fiber characterization}
\begin{figure}[htbp]
\centering
\fbox{\includegraphics[width=.9\linewidth]{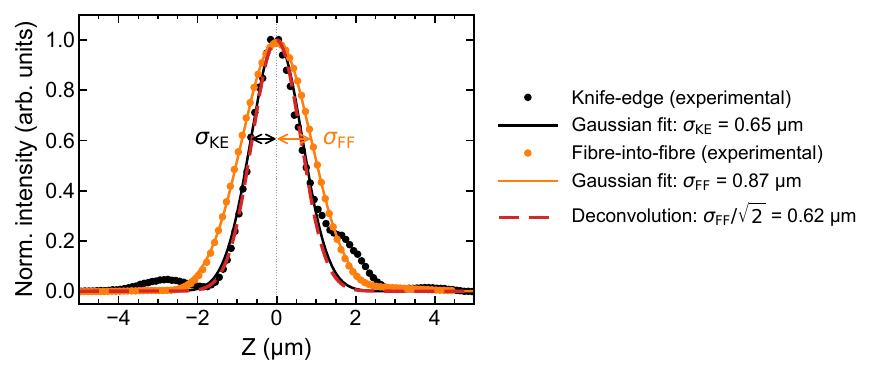}}
\caption{Spot profile of the lensed fiber. Black: derivative of the knife-edge signal with Gaussian fit ($\sigma_{\mathrm{KE}}=0.65$~$\mu$m). Orange: fiber-to-fiber coupling profile with Gaussian fit ($\sigma_{\mathrm{FF}}=0.87$~$\mu$m). Red dashed line: single-spot profile obtained from $\sigma_{\mathrm{FF}}/\sqrt{2}=0.62$~$\mu$m.}
\label{S:fig:probe}
\end{figure}

Both the forward model and the Richardson--Lucy (RL) deconvolution require the spot profile of the lensed fiber that probes the waveguide facet~\cite{Rodrigues2023}. We used single-mode lensed fibers (OZ Optics TSMJ-3A-1550-9/125, and the polarization-maintaining TPMJ-3A-1550-9/125) with a specified $1/e^2$ spot diameter of $2w=2.0\pm0.5$~$\mu$m at $\lambda=1550$~nm. Because the spot size determines the blur that is removed from the measured mode profiles, we characterized it by two independent methods (Fig.~\ref{S:fig:probe}). We write a Gaussian intensity profile as
\begin{equation}
I(z) \propto \exp\left(-\frac{z^2}{2 \sigma^2}\right),
\end{equation}
with standard deviation $\sigma$ and $1/e^2$ diameter $2w=4\sigma$.

In the knife-edge method\cite{Khosrofian1983}, the lensed fiber was translated across a razor blade placed in its focal plane, and the transmitted power $P(z)$ was recorded with an InGaAs photodiode. A Gaussian fit to $dP/dz$ gives $\sigma_{\mathrm{KE}}=0.65$~$\mu$m, that is, $2w=2.61$~$\mu$m.

In the fiber-to-fiber method, the razor blade was replaced by a second lensed fiber of the same type (polarization-maintaining version), and the coupled power was recorded while one fiber was scanned across the other. For two Gaussian beams, the coupled power versus lateral offset is again Gaussian with $\sigma_{\mathrm{FF}}^2=\sigma_1^2+\sigma_2^2$. The fit gives $\sigma_{\mathrm{FF}}=0.87$~$\mu$m. Assuming equal spot sizes, the single-spot value is $\sigma=\sigma_{\mathrm{FF}}/\sqrt{2}=0.62$~$\mu$m ($2w=2.47$~$\mu$m). The two methods agree within 5\%. Both values lie at the upper end of the specified range, which underlines the need for this calibration.

\subsection{Mode reconstruction}
In both the forward model and the RL deconvolution~\cite{Richardson1972, Lucy1974}, the probe is modeled as a Gaussian spot. At focus, its $1/e^2$ diameter is taken as the mean of the knife-edge and fiber-to-fiber values, $2w_0=2.54\pm0.15$~$\mu$m (95\% confidence interval). The waveguide facet may not lie exactly in the focal plane during a scan. We therefore allow for a defocus $\Delta_y$ along the propagation direction, which enlarges the probe according to Gaussian beam propagation,
\begin{equation}
w(\Delta_y) = w_0 \sqrt{1+\left(\frac{\Delta_y}{z_R}\right)^2},
\qquad
z_R= \frac{\pi w_0^2}{\lambda},
\label{S:eq:defocus}
\end{equation}
where $z_R = 3.3$~$\mu$m is the Rayleigh length at $\lambda=1550$~nm. For each scan, $\Delta_y$ is determined with the forward model. In this model, the measured map is described by the simulated mode intensity $I_{\mathrm{sim}}$ convolved with the probe,
\begin{equation}
M_{\mathrm{model}}(x,z)= A\left[I_{\mathrm{sim}} \ast G_{w(\Delta_y)} \right](x-x_0,\,z-z_0),
\qquad
G_w(x,z) \propto \exp\left[-\frac{2(x^2+z^2)}{w^2} \right],
\end{equation}
with the amplitude $A$, the defocus $\Delta_y$, and the lateral offsets $(x_0,z_0)$ as fit parameters. These parameters are obtained by minimizing the mean squared error (MSE) between $M_{\mathrm{model}}$ and the measured map. The resulting probe size $w(\Delta_y)$ is then used as the point-spread function for the RL deconvolution of the same scan, so that both methods rely on identical input.

The RL algorithm iteratively estimates the mode intensity $u$ from the measured map $d$ and the point-spread function $P$,
\begin{equation}
u_{k+1}=u_k \left( \frac{d}{u_k \ast P} \star P \right),
\label{S:eq:RL}
\end{equation}
where $k$ is the iteration index and $\star$ denotes cross-correlation. The iteration starts from a uniform map. Because the RL algorithm increasingly amplifies noise as the iteration proceeds, it is stopped once the MSE between $d$ and $u_k \ast P$ no longer improves significantly.

The error bars of the mode sizes in Fig.~7 of the main text include the uncertainty of the probe and of the deconvolution procedure. For the probe, we include the uncertainty of the focal spot size and a defocus range of $\pm 2$~$\mu$m around the fitted value. For the deconvolution, we also vary the stopping point over a range of iteration numbers near the MSE plateau. The error bars span the full range of mode sizes obtained over all these variations.

Strictly, the signal coupled into the probe fiber is the squared modulus of the overlap between the mode field and the fiber field. It equals an intensity convolution only for modes with a flat phase front. For Gaussian-like fundamental modes the two descriptions are equivalent. For higher-order modes, whose adjacent lobes have opposite field sign, the field overlap deepens the minima between the lobes compared with the intensity convolution. The intensity-convolution model is therefore an approximation for the higher-order modes. This approximation does not affect the lobe count used for mode identification, and it affects the extracted lateral FWHM only weakly.

\section{Polarization hybridization in WG1}\label{S:sec:hyb}
\begin{figure}[htbp]
\centering
\fbox{\includegraphics[width=.9\linewidth]{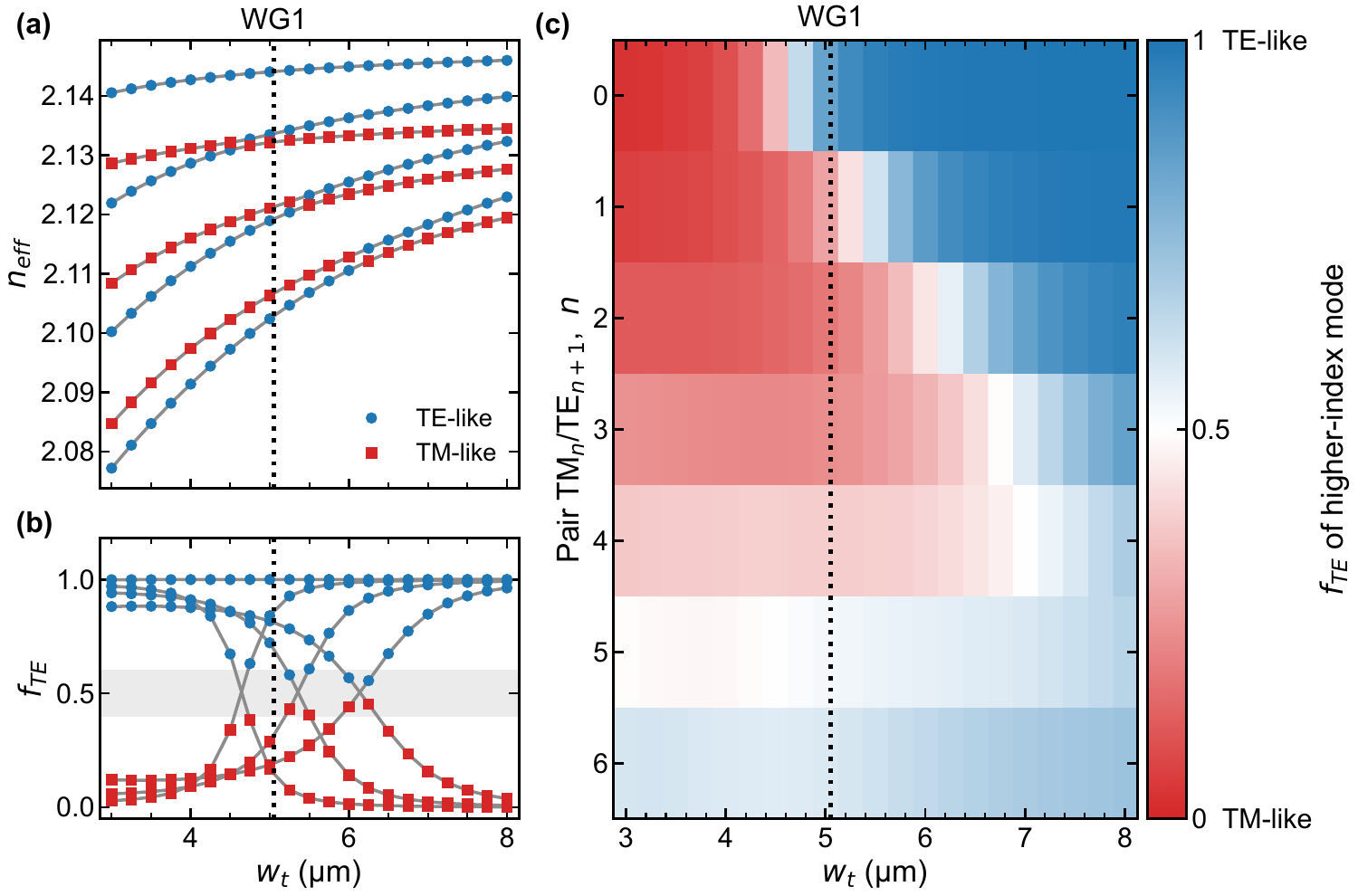}}
\caption{Width dependence of the simulated modes of WG1 at $\lambda=1550$~nm. (a) Effective index and (b) TE fraction $f_{\mathrm{TE}}$ of the seven highest-index modes versus top width $w_t$. Circles denote TE-like and squares TM-like modes. The shaded band in (b) marks mixed polarization ($0.4<f_{\mathrm{TE}}<0.6$). (c) $f_{\mathrm{TE}}$ of the higher-index mode of each TM$_n$/TE$_{n+1}$ pair. The dotted line marks the fabricated width $w_t=5.05$~$\mu$m.}
\label{S:fig:hyb}
\end{figure}

To identify the origin of the mixed-polarization modes of WG1, we computed its modes at $\lambda=1550$~nm while varying the top width $w_t$ from 3 to 8~$\mu$m, keeping all other parameters fixed. Figure~\ref{S:fig:hyb}(a) shows the effective indices of the seven highest-index modes. All effective indices increase with width as the lateral confinement relaxes, but the TE-like modes rise faster than the TM-like modes. Each TM$_n$ mode therefore approaches the TE$_{n+1}$ mode. Because the vertically asymmetric air/YIG/GGG cross-section couples the two polarizations~\cite{Dai2012}, the modes form anticrossings at which their polarization character is exchanged. Near the anticrossings, the TE polarization fraction lies in the range $0.4<f_{\mathrm{TE}}<0.6$ [shaded band in Fig.~\ref{S:fig:hyb}(b)].

The fabricated WG1 ($w_t=5.05$~$\mu$m) lies just beyond the TM$_0$/TE$_1$ anticrossing ($w_t=4.64$~$\mu$m) and below the TM$_1$/TE$_2$ anticrossing ($w_t=5.36$~$\mu$m), so its low-order modes are only partially hybridized. Figure~\ref{S:fig:hyb}(c) shows $f_{\mathrm{TE}}$ of the higher-index mode of each TM$_n$/TE$_{n+1}$ pair. The anticrossings broaden with increasing mode order. From $n=4$ onward, both modes of a pair remain mixed over the entire width range. These are the modes classified as mixed polarization in Fig.~4(b) of the main text.

\section{Analysis of the polarization-beating chirp}\label{S:sec:chirp}
The local fringe period $\Delta\lambda_P(\lambda)$ in Fig.~5(d) of the main text was obtained from the spacing between consecutive maxima (and minima) of $V_{\mathrm{norm}}(\lambda)$ located with a peak-finding algorithm. The chirp rate $C$ is the slope of a linear least-squares fit to $\Delta\lambda_P(\lambda)$. Differentiating $\Delta\lambda_P=\lambda^2/(|\Delta n_g|L)$ gives
\begin{equation}
C=\frac{d\Delta\lambda_P}{d\lambda}=\frac{2\Delta\lambda_P}{\lambda}-\frac{\Delta\lambda_P}{|\Delta n_g|}\frac{d|\Delta n_g|}{d\lambda},
\end{equation}
and hence
\begin{equation}
\frac{d|\Delta n_g|}{d\lambda}=\frac{|\Delta n_g|}{\Delta\lambda_P}\left(C_0-C\right),\qquad C_0=\frac{2\Delta\lambda_P}{\lambda}.
\label{S:eq:dispersion}
\end{equation}
With $\mathrm{sgn}(\Delta n_g)$ taken from the simulations, Eq.~\ref{S:eq:dispersion} yields the values of $\partial\Delta n_g/\partial\lambda$ listed in Table~2 of the main text.

To relate the wavelength dependence to the height dependence, we use the scale invariance of Maxwell's equations. If the material dispersion is neglected, the modal indices depend on the geometry only through the ratios of its dimensions to the wavelength, $n=F(h/\lambda, w_b/\lambda, w_t/\lambda, \ldots)$. Scaling all dimensions together with the wavelength then gives
\begin{equation}
\lambda\frac{\partial n}{\partial\lambda}=-\left(h\frac{\partial n}{\partial h}+w_b\frac{\partial n}{\partial w_b}+w_t\frac{\partial n}{\partial w_t}+\ldots\right)\approx-h\frac{\partial n}{\partial h},
\end{equation}
where the last step uses the fact that the modal properties of these flat waveguides are dominated by the height. The same relation holds for $\Delta n_g$, so that $\partial\Delta n_g/\partial\lambda\approx-(h/\lambda)\,\partial\Delta n_g/\partial h$. Positive (negative) slopes of the simulated $\Delta n_g(h)$ in Fig.~5(c) of the main text therefore correspond to negative (positive) group-birefringence dispersion. The material dispersion of YIG and GGG adds a correction that is small compared with the geometric contribution near the ZGB condition. The same argument implies that the ZGB wavelength scales approximately with height, $\lambda_{\mathrm{ZGB}}\propto h$, which is the basis of the wavelength-compensation estimate in Section~4.3 of the main text.

The same scaling argument relates the phase and group birefringence. Applying Euler's relation for the scale-invariant function $\Delta n(x_1,x_2,\ldots)$, where $x_i$ are the cross-sectional dimensions measured in units of $\lambda$, to Eq.~(1) of the main text gives
\begin{equation*}
\Delta n_g=\Delta n-\lambda\frac{\partial\Delta n}{\partial\lambda}=\Delta n+\sum_i x_i\frac{\partial\Delta n}{\partial x_i}.
\end{equation*}
The sum is the derivative of $\Delta n$ with respect to a uniform scaling of the cross-section at fixed shape. If $\Delta n$ depended only on the shape (for example, on the aspect ratio $\Gamma$), the sum would vanish and the $\Delta n_g=0$ and $\Delta n=0$ contours would coincide. The small displacement between the two contours in Fig.~8(b) of the main text therefore measures the residual size dependence of $\Delta n$.

\section{Phase matching of magnon-mediated TE--TM conversion}\label{S:sec:QPM}
This section provides the estimates behind Section~4.2 of the main text. The GVD parameters used below are derived in Section~\ref{S:sec:GVD}. A magnon with wavevector $q$ along the waveguide modulates the Faraday component of the magnetization along the propagation direction $y$ and thereby couples the TE$_0$ and TM$_0$ modes. In the undepleted-pump approximation, coupled-mode theory gives the amplitude of the generated TM sideband as
\begin{equation}
\frac{\mathrm{d}A_{\mathrm{TM}}}{\mathrm{d}y}=-i\,\kappa\,A_{\mathrm{TE}}\,e^{i\delta y},\qquad \delta=\Delta\beta-q,\qquad \kappa\approx\xi\,\theta_F\,\delta_m ,
\label{S:eq:S_cmt}
\end{equation}
where $A_{\mathrm{TE}}$ and $A_{\mathrm{TM}}$ are the slowly varying amplitudes of the TE$_0$ and TM$_0$ modes, normalized such that $|A|^2$ is the guided power. Here, $\theta_F\approx175^\circ$/cm (3.05~rad/cm) is the saturation Faraday rotation of YIG at 1550~nm~\cite{Dotsch2005}, and $\delta_m$ is the precession amplitude of the magnetization component along $y$ relative to the saturation magnetization. The factor $\xi\lesssim0.5$ combines the overlap of the TE and TM fields within YIG with the relevant spatial Fourier component of the magnon. The mismatch $\Delta\beta=\beta_{\mathrm{TE}}(\omega)-\beta_{\mathrm{TM}}(\omega\pm\Omega)$ refers to the TM sideband, which is shifted by the magnon frequency $\Omega$. This shift changes $\Delta\beta$ by $\bar n_g\Omega/c\approx2.4\times10^{2}$~rad/m for $\Omega/2\pi=5$~GHz. The change is negligible compared with $\Delta\beta\sim10^{5}$~rad/m, but it is comparable to the QPM acceptance for $L_{\mathrm{int}}=6.56$~mm [Eq.~\ref{S:eq:S_tol}]. It is a fixed offset that is included in the choice of the antenna period. Over an interaction length $L_{\mathrm{int}}$, the conversion efficiency is
\begin{equation}
\eta=\left|\frac{A_{\mathrm{TM}}(L_{\mathrm{int}})}{A_{\mathrm{TE}}(0)}\right|^2=\left(\kappa L_{\mathrm{int}}\right)^2\,\mathrm{sinc}^2\!\left(\frac{\delta L_{\mathrm{int}}}{2}\right),
\label{S:eq:S_eta}
\end{equation}
with $\mathrm{sinc}(x)=\sin x/x$.

\textit{Efficiency.} For $\delta_m=10^{-2}$ and $\xi=0.5$, $\kappa\approx1.5$~rad/m. A phase-matched interaction ($\delta=0$) then gives $\eta\approx1.0\times10^{-4}$ for $L_{\mathrm{int}}=6.56$~mm and $\eta\approx2.3\times10^{-6}$ for $L_{\mathrm{int}}=1$~mm. Without phase matching ($q=0$, uniform mode), Eq.~\ref{S:eq:S_eta} saturates at $\eta\leq(2\kappa/\Delta\beta)^2$, which is $3\times10^{-10}$--$4\times10^{-9}$ for $\Delta n=4.9$--$1.2\times10^{-2}$. These numbers are order-of-magnitude estimates. They show that phase matching is essential and that resonant enhancement in a cavity is required for practical efficiencies.

\textit{Tolerance.} The half-power acceptance of Eq.~\ref{S:eq:S_eta}, $|\delta|L_{\mathrm{int}}\leq2.78$, translates into a tolerance on the phase birefringence of
\begin{equation}
|\delta(\Delta n)|\leq\frac{2.78\,\lambda}{2\pi L_{\mathrm{int}}}\approx0.44\,\frac{\lambda}{L_{\mathrm{int}}} .
\label{S:eq:S_tol}
\end{equation}
This gives $1.0\times10^{-4}$ for $L_{\mathrm{int}}=6.56$~mm and $6.9\times10^{-4}$ for $L_{\mathrm{int}}=1$~mm. With $\partial\Delta n/\partial h\approx7\times10^{-5}$~nm$^{-1}$ near $h=0.6$~$\mu$m (main text, Fig.~4(d)), these values correspond to height tolerances of about $\pm1.5$~nm and $\pm10$~nm, respectively. Away from the ZGB condition, a residual mismatch can be compensated by tuning the wavelength. Because $\partial\Delta\beta/\partial\lambda=-2\pi\Delta n_g/\lambda^2$, an error $\delta(\Delta n)$ is compensated by a wavelength shift $\delta\lambda\approx\lambda\,\delta(\Delta n)/\Delta n_g$, about 50~nm for $\delta(\Delta n)=7\times10^{-4}$ and $|\Delta n_g|=2\times10^{-2}$.

\textit{Optical bandwidth.} Inserting Eq.~\ref{S:eq: S_dbeta} into $\delta$ with a fixed $q$ shows that the phase-matching bandwidth is governed by the group birefringence. For $\Delta n_g\neq0$, the half-power bandwidth is
\begin{equation}
\Delta\lambda_{\mathrm{PM}}\approx0.89\,\frac{\lambda^2}{|\Delta n_g|\,L_{\mathrm{int}}},
\label{S:eq:S_bwPM}
\end{equation}
which is about 16~nm for $|\Delta n_g|=2\times10^{-2}$ and $L_{\mathrm{int}}=6.56$~mm. At the ZGB condition, the linear term vanishes and the bandwidth is limited by $\Delta\beta_2$. The condition $\tfrac{1}{2}|\Delta\beta_2|(\omega-\omega_0)^2L_{\mathrm{int}}\leq2.78$ gives a full bandwidth of about 14~THz ($\approx110$~nm) for $L_{\mathrm{int}}=6.56$~mm. A single quasi-phase-matching period therefore covers all mode pairs within the 1.14-THz triple-resonance bandwidth of Eq.~\ref{S:eq:S_bw}.

\textit{Implementation.} A meander or interdigital microwave antenna with period $\Lambda=L_B=\lambda/\Delta n$ supplies the wavevector $q=2\pi/\Lambda$ locally along the interaction length. This relaxes the need for long-range spin-wave propagation, which is limited to sub-millimeter to millimeter lengths in thin, patterned YIG~\cite{Serga2010, Chumak2015, Qin2018}. The antenna period fixes $q$, and the static bias field tunes the magnon frequency to the TE--TM splitting of the cavity. In an FP cavity, the standing optical waves contain co- and counter-propagating components. Because $q\ll2\beta$, the magnon couples only the co-propagating components, so Eqs.~\ref{S:eq:S_cmt}--\ref{S:eq:S_bwPM} apply per pass, and the cavity enhances the conversion by the number of round trips, of order $\mathcal{F}/\pi$ for a finesse $\mathcal{F}$.

\section{Group-velocity dispersion near the ZGB condition}\label{S:sec:GVD}
\begin{figure}[htbp]
\centering
\fbox{\includegraphics[width=.9\linewidth]{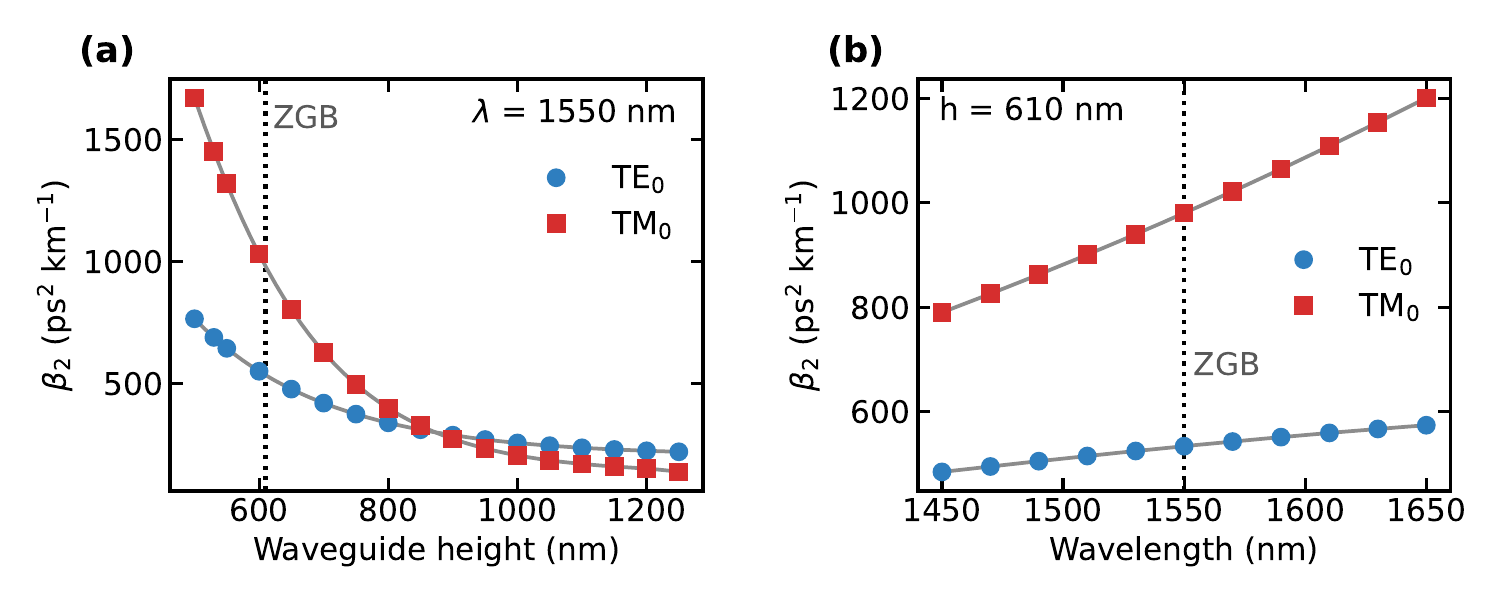}}
\caption{Simulated GVD parameter $\beta_2$ of the TE$_0$ (circles) and TM$_0$ (squares) modes for the interpolated geometry series. (a) $\beta_2$ at $\lambda=1550$~nm versus waveguide height. (b) $\beta_2$ versus wavelength at the ZGB height $h=610$~nm. The dotted lines mark the ZGB condition ($h=610$~nm, $\lambda=1550$~nm). Both modes show normal dispersion ($\beta_2>0$).}
\label{S:fig:gvd}
\end{figure}

At a given height, the group birefringence $\Delta n_g$ vanishes only at a single wavelength. How quickly it departs from zero is set by the group-velocity dispersion (GVD) of the two fundamental modes. In a Fabry--P\'erot (FP) cavity operated at the ZGB condition, the GVD therefore determines the residual, second-order variation of the TE--TM splitting and limits the number of longitudinal mode pairs that can be triple-resonant simultaneously. Figure~\ref{S:fig:gvd} shows the simulated GVD of the TE$_0$ and TM$_0$ modes near the ZGB condition for the interpolated geometry series of Section~\ref{S:sec:geom}.

Around a reference frequency $\omega_0$, the propagation constant $\beta$ of each polarization family $p\in\{\mathrm{TE},\mathrm{TM}\}$ can be expanded as~\cite{agrawal2012nonlinear}
\begin{equation}
\beta^{(p)}(\omega)=\beta^{(p)}_0+\beta^{(p)}_1(\omega-\omega_0)+\tfrac{1}{2}\beta^{(p)}_2(\omega-\omega_0)^2,
\label{S:eq: mismatch}
\end{equation}
where $\beta^{(p)}_1=n^{(p)}_g/c$ is the inverse group velocity, $\beta^{(p)}_2$ is the GVD parameter, and $c$ is the speed of light in vacuum. The TE--TM phase mismatch is then
\begin{equation}
\Delta\beta(\omega) = \Delta\beta_0 + \frac{\Delta n_g}{c}\,(\omega-\omega_0)
+ \frac{1}{2}\,\Delta\beta_2\,(\omega-\omega_0)^2 ,
\label{S:eq: S_dbeta}
\end{equation}
with the group birefringence $\Delta n_g=n_{g,\mathrm{TE}}-n_{g,\mathrm{TM}}$ and the differential GVD $\Delta\beta_2=\beta_{2,\mathrm{TE}}-\beta_{2,\mathrm{TM}}$. With $\omega=2\pi c/\lambda$, the two quantities are related by
\begin{equation}
\frac{\mathrm{d}\Delta n_g}{\mathrm{d}\lambda} = -\frac{2\pi c^2}{\lambda^2}\,\Delta\beta_2 .
\label{S:eq: S_slope}
\end{equation}
The differential GVD is thus the frequency-domain counterpart of the group-birefringence dispersion measured with the chirp analysis of Section~\ref{S:sec:chirp}.

In a cavity of length $L$, the resonances satisfy $2L\beta^{(p)}(\omega)=2\pi m$, where $m$ is the longitudinal mode number. From Eq.~\ref{S:eq: S_dbeta}, the splitting $\Delta\omega_{\mathrm{TE\text{-}TM}}=\omega^{(\mathrm{TE})}-\omega^{(\mathrm{TM})}$ of a TE--TM mode pair near frequency $\omega$ is
\begin{equation}
\Delta\omega_{\mathrm{TE\text{-}TM}}(\omega)\simeq\Delta\omega_0-\frac{\Delta n_g}{\bar n_g}\,(\omega-\omega_0)
-\frac{c\,\Delta\beta_2}{2\bar n_g}\,(\omega-\omega_0)^2 ,
\label{S:eq:S_split}
\end{equation}
where $\Delta\omega_0$ is the splitting at $\omega_0$ and $\bar n_g$ is the mean group index. The linear term arises from the group birefringence and the quadratic term from its dispersion. At the ZGB condition ($\Delta n_g=0$ at $\omega_0$), the linear term vanishes and the splitting departs from $\Delta\omega_0$ only quadratically, at a rate set by $\Delta\beta_2$. The GVD of the individual modes therefore enters the splitting only through their difference.

Both modes show normal dispersion, which increases strongly with decreasing height, most strongly for TM$_0$ as it approaches cutoff [Fig.~\ref{S:fig:gvd}(a)]. At the ZGB condition, $\beta_{2,\mathrm{TE}}=534$~ps$^2$\,km$^{-1}$ and $\beta_{2,\mathrm{TM}}=980$~ps$^2$\,km$^{-1}$, which gives $\Delta\beta_2=-446$~ps$^2$\,km$^{-1}$. Equation~\ref{S:eq: S_slope} converts this into $\mathrm{d}\Delta n_g/\mathrm{d}\lambda \approx 1.05\times10^{-4}$~nm$^{-1}$ at the ZGB condition. This value is consistent with the scale-invariance estimate of Section~S6, $\mathrm{d}\Delta n_g/\mathrm{d}\lambda \approx -(h/\lambda)\,\partial\Delta n_g/\partial h \approx 1.2\times10^{-4}$~nm$^{-1}$, and is of the same order as the group-birefringence dispersion measured for WG4 (Table~2 of the main text).

Requiring the quadratic term in Eq.~\ref{S:eq:S_split} to remain below the optical cavity linewidth $\kappa_c$ (angular frequency) gives the full bandwidth over which the triple-resonance condition is fulfilled simultaneously,
\begin{equation}
2\Delta\omega_{\max}=2\sqrt{\frac{2\bar n_g\,\kappa_c}{c\,|\Delta\beta_2|}} .
\label{S:eq:S_bw}
\end{equation}
For $\Delta\beta_2=-446$~ps$^2$\,km$^{-1}$, $\bar n_g\approx2.3$, and $\kappa_c/2\pi=50$~MHz, this yields $2\Delta\omega_{\max}/2\pi\approx1.14$~THz ($\approx9$~nm). This bandwidth contains about 115 TE--TM mode pairs for $L=6.56$~mm (FSR~$\approx10$~GHz).

When the cavity is driven by an optical frequency comb with a tooth spacing equal to the FSR at $\omega_0$, the pumped resonances also detune from the equidistant comb teeth. For TE$_0$ pumping, Eq.~\ref{S:eq: mismatch} gives the detuning
\begin{equation}
\delta_{\mathrm{comb}}(\omega)\simeq-\frac{c\,\beta^{(\mathrm{TE})}_2}{2n^{(\mathrm{TE})}_g}\,(\omega-\omega_0)^2 .
\label{S:eq:S_comb}
\end{equation}
With $\beta^{(\mathrm{TE})}_2=534$~ps$^2$\,km$^{-1}$, $|\delta_{\mathrm{comb}}|$ remains below $\kappa_c$ over 1.05~THz. Pumping TM$_0$ ($\beta^{(\mathrm{TM})}_2=980$~ps$^2$\,km$^{-1}$) would reduce this to about 0.77~THz. For TE$_0$ pumping, comb overlap and TE--TM splitting therefore limit the multiplexed bandwidth to a similar extent.

\end{document}